%% file: main.tex
\documentclass[11pt]{article}
\usepackage[margin=1in]{geometry}
\usepackage[T1]{fontenc}
\usepackage{lmodern}
\usepackage[authoryear,round]{natbib}

\input{math_commands.tex}

\usepackage{tikz}
\usetikzlibrary{decorations.pathmorphing}
\usepackage{hyperref}
\usepackage{url}
\usepackage{mathrsfs}
\usepackage{algorithm}
\usepackage{algpseudocode}

\title{Graph Augmentation for Minimizing Effective Resistances using Column Subset Selection}

\author{Prasanth Yalamanchili\thanks{Kahlert School of Computing, University of Utah, \texttt{prasanthco100@gmail.com}} \and Aditya Bhaskara\thanks{Kahlert School of Computing, University of Utah, \texttt{a.bhaskara@utah.edu}}}
\date{}

\newtheorem{theorem}{Theorem}[section]
\newtheorem{lemma}[theorem]{Lemma}

\newtheorem{proposition}[theorem]{Proposition}
\newtheorem{observation}[theorem]{Observation}

\newtheorem{definition}[theorem]{Definition}

\renewcommand{\Tr}{\operatorname{Tr}}

\newcommand{\spanop}{\operatorname{span}}
\renewcommand{\argmin}{\operatorname*{arg\,min}}
\renewcommand{\argmax}{\operatorname*{arg\,max}}
\newcommand{\kirch}{\mathcal{K}}
\newcommand{\diam}{\Gamma}

\newcommand{\lap}{\mathcal{L}}
\newcommand{\CVSSUM}{\textup{\textsc{Cvs-Sum}}}
\newcommand{\CVSMAX}{\textup{\textsc{Cvs-Max}}}
\begin{document}

\maketitle

\begin{abstract}
A common goal in network design is to augment a given graph in order to improve its ``connectivity''. In this paper we consider connectivity metrics based on effective resistances between vertices. The \emph{Kirchhoff index} of a graph is defined as the average of all the pairwise effective resistances between vertices (and is proportional to the trace of the Laplacian inverse). The \emph{resistance diameter} is defined as the maximum pairwise effective resistance. Both these quantities have been used as metrics for ``well-connectedness'' of a graph. For each of these objectives, we consider the following problem: given a budget $k$, add at most $k$ new edges (of unit resistance) to a graph so as to minimize the objective value of the resulting graph. In this paper, we develop new approximation guarantees for both the objectives that significantly improve upon known results. 

The key to our algorithms is a novel connection between minimizing the objectives above and ``column-wise'' variants of the popular \emph{column subset selection} problem (CSS). Informally, the aim is to choose $k$ columns of a given matrix so that \emph{every other} column can be approximated well using the span of the chosen columns. We design new local-search based algorithms for these variants of CSS, which form our main algorithmic contribution; these then allow us to obtain new approximation guarantees for graph augmentation.
\end{abstract}

\section{Introduction}\label{sec:introduction}
\input{introduction}

\subsection{Our Results and Techniques}\label{sec:results}

We consider the following setting: let $G = (V, E)$ be a given undirected, unweighted graph, and let $|V|=n$ and $|E|=m$ as usual. The effective resistance between $u, v \in V$ will be denoted $R_G(u, v)$; it is defined as the potential difference induced between $u$ and $v$ when a unit of current flows from $u$ to $v$, when the graph is viewed as an electrical circuit with each edge being a unit resistor. The well-known connection to the Laplacian is described in Section~\ref{sec:prelims}. In graph augmentation, we are given a budget $k$ and the goal is to add at most $k$ new edges to the graph. If $F \in \binom{V}{2} \setminus E$ is a set of edges, we denote by $G\cup F$ the graph $G = (V, E\cup F)$. A slight variant of the problem is to allow adding existing edges, in which case we view them as parallel edges. We will restrict to the case without parallel edges in this work.

The \emph{normalized} Kirchhoff index is defined as the average pairwise effective resistance, i.e.,
\begin{equation*}
    \kirch ^{avg}_{G}=\frac{\sum_{u < v}R_G(u,v)}{ \binom{n}{2}}.
\end{equation*}
Our first result can now be stated as follows.

\begin{theorem}[Informal version of Theorem~\ref{thm:kirchhoff-edge-augmentation}]
Let $G$ be a given graph, and let $F^*$ be a set of edges that minimizes the objective $\kirch^{avg}_{G \cup F}$ subject to $|F| \le k$. There is a polynomial time algorithm that for any parameter $\eps>0$, finds a set $F$ of size $\le k (2+\epsilon)$ edges and achieves
\[ \kirch^{avg}_{G \cup F} \le O\left( \frac{1}{\epsilon} \right) \kirch^{avg}_{G \cup F^*} + 2.\]
\end{theorem}

In other words, we violate the budget by a factor approximately 2, and we obtain an \emph{additive} overhead of $2$. Since all edges have unit resistance, we expect the optimum, $\kirch^{avg}_{G\cup F^*}$, to be $\Omega(1)$ in practice for sparse graphs, but nonetheless there can be ``well-connected'' graphs where the optimum is much smaller, so the additive constant is indeed a weakness of our method. The best known results on the problem come from the recent work of~\cite{yalamanchiliclustering}. They obtain a factor $O(k)$ approximation in our regime (where we violate the edge budget by a constant), using a clustering based procedure. We improve their bound significantly, from $O(k)$ to $O(1)$, modulo the additive constant. More interestingly, our techniques differ significantly from prior works (including the heuristics from~\citep{ghosh2008minimizing, predari2023greedy, zhou2025efficient}), going through a sequence of reductions as we describe below. 

Our next result concerns minimizing the \emph{resistance diameter}. Given graph $G$, define
\begin{equation*}
    \diam_{G}=\max_{u,v\in V}R_G(u,v).
\end{equation*}
Our result is the following.

\begin{theorem}[Informal version of Theorem~\ref{thm:resdiameter-edge-augmentation}]
Let $G$ be a given graph, and let $F^*$ be a set of edges that minimizes the objective $\diam_{G \cup F}$ subject to $|F| \le k$. There is a polynomial time algorithm that for any parameter $\eps>0$, finds a set $F$ of size $\le k (2+\epsilon)$ edges and achieves
\[ \diam_{G \cup F} \le O\left( \frac{1}{\epsilon^2} \right) \diam_{G\cup F^*} + 2.\]
\end{theorem}

For the case of resistance diameter, we are not aware of any algorithms with approximation guarantees~\citep{lu2025fast}.  Unlike for the case of Kirchhoff index, here it turns out that we can \emph{remove the additive constant} using a more sophisticated analysis, obtaining a purely multiplicative factor approximation. We defer the details of this result to Appendix~\ref{app:diameter-additive-term}.  

Both the results above proceed in three phases. First, we move to a \emph{single source} analogue of the Kirchhoff index or the resistance diameter. Using the metric property of 
effective resistances, we show that there always exists a source vertex $s$
such that connecting $s$ to a well-chosen set of $O(k)$ \emph{central
vertices} controls the Kirchhoff index (resp., resistance diameter) of the augmented graph, up to a factor of two. 

Second, we show that the central vertex
selection problem of interest (defined formally in Section~\ref{subsec:central-vertex-selection}, which is closely related to the work of~\cite{li2019current}) is \emph{equivalent} to the column subset selection problem, under a suitable norm. This is one of our key insights: we consider the grounded Laplacian $\lap_{-s}$ obtained from a fixed source $s$ (a matrix obtained by deleting the row and column of $\lap_G$ corresponding to $s$), and show that the objective of central vertex selection is \emph{exactly equal} to the objective of CSS applied to the Cholesky factor matrix $B$ of $\lap_{-s}^{-1}$. The proof is a consequence of the Schur complement identity, and is reminiscent of ideas used in~\cite{guruswami2012optimal}. (See Section~\ref{sec: reductions} for the details of the reduction.)

Finally, we apply CSS algorithms suited to each norm and translate the selected columns back into a set of edges of the form $(s,v)$ from the source, yielding the guarantees in the above results.

\vspace{-6pt}
\paragraph{Column subset selection (CSS) algorithms.}  Our second set of contributions concern CSS with the $\ell_{(2, q)}$ norm objective for the error, for $q \ge 2$. Recall that in the CSS problem, we are given a matrix $X \in \R^{d \times n}$ and the goal is to choose a subset $S$ of the columns of a prescribed size $r$, in order to minimize the norm of the residual matrix $(I - \Pi_S) X$, where $\Pi_S$ is the projection matrix onto the span of the chosen columns. If the residual matrix has columns $\{y_1, y_2, \dots, y_n\}$, the objective we consider is
\[  \|(I - \Pi_S) X\|_{(2,q)} := \left( \frac{\sum_{i\in [n]} \|y_i\|_2^q}{n} \right)^{1/q}.\]
When $q=2$, this corresponds to the standard Frobenius error version of the CSS problem, studied in~\cite{boutsidis2014near,guruswami2012optimal}. These works obtain nearly-tight bounds for case $q=2$. For general $q$, this problem is closely related to the problem of $\ell_q$ subspace approximation, studied in the works of~\citet{varadarajan2007approximating} and \citet{deshpande2007sampling}. The goal here is to find the best $r$-dimensional \emph{subspace} that approximates a given set of points (or columns) under the same $\ell_{(2,q)}$ error norm. There have been several works that also studied coresets for $\ell_q$ subspace approximation (see, e.g.,~\cite{clarkson2015input,
shyamalkumar2012efficient, deshpande2011algorithms}).  The early work of \citet{deshpande2007sampling} also studied the column-subset variant, which is our problem above, but the bounds they obtain are of a slightly different flavor. 

Our results are as follows. For $q=\infty$, we show the following.

\begin{theorem}[Informal version of
Theorem~\ref{thrm:final_thrm_linf_continuous}]
Given a matrix $X= [x_1,\ldots,x_n]\in\mathbb{R}^{d\times n}$, a budget $r$, and parameter $\epsilon>0$, let $\Delta^*$ be the minimum squared $\ell_{(2,\infty)}$-norm residual obtained by projecting $X$ onto a subspace of dimension at most $r$. There is a polynomial-time algorithm that finds a set $C$ of at most $(1+\epsilon)r$ columns such that
    \[
        \left\|(I_d-\Pi_C)X\right\|_{(2,\infty)}^2
        \le O\left(\frac{1}{\epsilon^2}\right) \Delta^*,
    \]
where $\Pi_{C}$ denotes the projection matrix on the subspace spanned by columns in $C$.
\end{theorem}

We show this $O(1/\varepsilon^2)$ dependence is \emph{asymptotically tight}: we construct matrix
instances for which any set of at most $(1+\varepsilon)r$ columns incurs an $\Omega(1/\varepsilon^2)$ factor relative to the optimal subspace, establishing a matching lower bound (Theorem~\ref{thm:linf-css-tightness}).  For the case of general $q \ge 2$, we obtain an analogous result, but the approximation factor increases to $O \left( \frac{1}{\epsilon^3} \right)$. (See Theorem~\ref{thm:general_lq_continuous}).

We remark that the goal in our guarantees is to have the rank (or number of columns chosen) be as close to $r$ as possible (e.g., $r(1+\eps)$), and we tolerate a $\text{poly}(1/\epsilon)$ loss in the approximation. This is complementary to traditional works on CSS, where the goal is to achieve error that is a $(1+\epsilon)$ factor of optimum, while violating the rank by $\text{poly}(1/\epsilon)$ or worse. Our choice is motivated by the application to edge augmentation, where it is crucial to add $\approx k$ edges.

\vspace{4pt}
\noindent {\bf Techniques. } Our algorithm for $q=\infty$ is extremely simple, based on one-swap local search with a regularized determinant potential function. Our analysis follows the high level template from works on local search for experiment design (e.g.,~\cite{madan2019combinatorial}), but these works require the number of columns chosen to be larger than the (ambient) dimension. To overcome this, we prove a new structural result showing that if there is an $r$ dimensional subspace that approximates all the data points within error $\Delta^*$, then any set of $(1+\eps)r$  columns must contain at least one column with a small ``ridge leverage score''; the local optimality conditions of the potential then bound the leverage score of every unselected column, which in turn bounds its residual. 

For the general $\ell_{(2,q)}$ objective, we extend our techniques by first solving an SDP relaxation that finds a near-optimal $(1+\varepsilon)$-approximate subspace of dimension $r(1+\varepsilon)$; we then rescale columns by their residual
from this rounded subspace and apply our $\ell_{(2,\infty)}$ local search algorithm to the normalized instance.  This yields a bicriteria algorithm that selects at most $r(1+\varepsilon)^2$ columns and achieves the desired bound on the $\ell_{(2,q)}$ residual error. (See~\ref{subsec:l_q norm} for details.)

\subsection{Related Work}\label{sec:related}

The literature on graph augmentation for improving connectivity is extensive. Several works appear in the data mining literature, motivated by applications like social networks (where edge additions are viewed as friend suggestions). Heuristics aside, there are two lines of work within theoretical CS that we wish to mention: the first is the line of work on network augmentation for minimizing the diameter (maximum shortest path distance between two nodes). Here, constant factor bi-criteria approximations are known, using clustering and combinatorial ideas~\cite{demaine2010minimizing, meyerson2009minimizing,bilo2012improved}. The second line of work is related to a different spectral objective, studied by~\cite{kolla2010subgraph}. They consider the problem of augmenting a graph using at most $k$ edges so as to optimize the \emph{algebraic connectivity}, defined as simply $\lambda_2$ of the (appropriately normalized) Laplacian. Effective resistances behave quite differently from both these metrics, and thus our results do not overlap much with these works in terms of techniques.

\section{Preliminaries}\label{sec:prelims}
Throughout the paper, $G=(V,E)$ denotes a connected, undirected graph with $n=|V|$. We write $\lap_G$ for the graph Laplacian and $\lap_G^\dagger$ for its Moore--Penrose pseudoinverse. For a vertex $u\in V$, $e_u \in \mathbb{R}^{n}$ denotes the standard basis vector corresponding to coordinate $u$.

\subsection{Effective resistance, Kirchhoff index, and resistance diameter}
For any two vertices $u,v \in V$, the effective resistance between $u$ and $v$ in a graph $G=(V,E)$ is defined as the voltage difference induced between $u$ and $v$ when one unit of current is injected at $u$ and extracted from $v$, assuming that each edge has unit resistance. It is well known (see, e.g.,  \cite{doyle1984random}) to be given by
\begin{equation*}
    R_G(u,v)=(e_u - e_v)^\top \lap_{G}^\dagger (e_u - e_v),
\end{equation*}
An equivalent characterization of effective resistance is given by \emph{Thomson's Principle} \citep{doyle1984random}. If $\mathcal{F}_{u \rightarrow v}$ denotes the set of all unit flows from $u$ to $v$ in $G$, then the effective resistance between $u$ and $v$ is given by
\begin{equation}\label{eq:thomson's}
    R_{G}(u,v) = \min_{f\in\mathcal{F}_{u \rightarrow v}} \mathcal{E}(f)
\end{equation}
where $\mathcal{E}(f) =  \sum_{e\in E} f_e^2$ denotes the energy of the flow $f \in \mathbb{R}^{|E|}$, and $f_e$ denotes the amount of flow through edge $e$ in the flow $f$ (i.e., the $e$-th coordinate of the vector $f$).

Effective resistance is a metric on the vertex set $V$ and is monotone under edge additions, in the sense that adding edges to a graph can only decrease the effective resistance between any pair of vertices \citep{doyle1984random}. We now define the key resistance-based graph metrics used throughout the paper.

\begin{definition}[Kirchhoff index]\label{def:kirchhoff-index}
The \emph{Kirchhoff index} of a connected graph $G$ is the sum of the effective resistances over all unordered pairs of vertices:
\begin{equation*}
    \kirch_{G}=\sum_{u < v}R_G(u,v)  = n \cdot \Tr[\lap_{G}^{\dagger}]= n \cdot \sum_{i =2}^{n} \frac{1}{\lambda_i},
\end{equation*}
where $\lambda_i$ denotes the $i$-th smallest eigenvalue of $\lap_G$. The normalized Kirchhoff index, equivalently the average pairwise effective resistance, is
\begin{equation*}
    \kirch ^{avg}_{G}=\frac{\sum_{u < v}R_G(u,v)}{ \binom{n}{2}}.
\end{equation*}
\end{definition}

The Kirchhoff index provides a global measure of connectivity by quantifying the total electrical distance across all vertex pairs. Its normalized version measures the average electrical distance between vertex pairs.

\begin{definition}[Resistance diameter]\label{def:resistance-diameter}
The \emph{resistance diameter} of a graph $G$ is defined as
\begin{equation*}
    \diam_{G}=\max_{u,v\in V}R_G(u,v).
\end{equation*}
\end{definition}
The resistance diameter captures the largest effective resistance between any pair of vertices and therefore measures the worst-case electrical separation in the graph.

\subsection{Set-vertex effective resistance} \label{defsec:set-effective-resistance}

For a nonempty set $S\subseteq V$ and a vertex $u\notin S$, the set-vertex effective resistance $R_G(u,S)$ measures the effective resistance from $u$ to the grounded terminal set $S$. Equivalently, the vertices in $S$ are short-circuited into a single terminal and held at potential zero. This quantity is given by \citep{li2019current}
\begin{equation}\label{eq:set-resistance-laplacian}
    R_G(u,S)=e_u^\top \lap_{-S}^{-1}e_u,
\end{equation}
where $\lap_{-S}$ is the principal submatrix obtained by deleting the rows and columns indexed by $S$ from the Laplacian matrix $\lap_G$, and $e_u$ is the standard basis vector corresponding to $u$ in $\mathbb{R}^{n-|S|}$. 

From the flow perspective, if $\mathcal{F}_{u\to S}$ is the set of all unit flows from $u$ to the set $S$, then
\begin{equation}\label{eq:set-resistance-flow}
    R_G(u,S)=\min_{f\in\mathcal{F}_{u\to S}}\mathcal{E}(f).
\end{equation}
If $u\in S$, we define $R_G(u,S)=0$, since $u$ is already short-circuited to the grounded set $S$.

\subsection{Central vertex selection}
\label{subsec:central-vertex-selection}

We consider two central-vertex selection problems based on set-vertex
effective resistances as in \cite{li2019current}. Given a budget $t$, the goal is to choose a nonempty
set of at most $t$ vertices that minimizes either the sum or the maximum of
the set effective resistances from the selected set to all vertices in the graph.

\begin{definition}[Central Vertex Selection Problems]\label{defn:cvs}
Given a graph $G=(V,E)$ and a budget $t \ge 1$,  find a nonempty set
$P\subseteq V$ with $|P|\le t$ so as to minimize the following objectives.
\begin{enumerate}
    \item \CVSSUM{} Problem: the objective function is $\sum_{v \in V} R_G(P, v)$.
    \item \CVSMAX{} Problem: the objective function is $\max_{v\in V} R_G(P, v)$.
\end{enumerate}
In the \emph{source constrained} version of \CVSSUM{}, we are given a fixed source $s$, and the goal is to find  $P \subseteq V$ with $|P| \le t$, to minimize $\sum_{v\in V} R_G(P \cup\{s\}, v)$. The source constrained version of \CVSMAX{} is defined analogously.
\end{definition}

\subsection{Column subset selection}\label{sec:prelims:css}
Given a matrix $X =[x_1,\dots,x_n]\in\mathbb{R}^{d\times n}$ with column vectors $\{x_i\}_{i=1}^n$ and an integer $k\le n$, the column subset selection problem asks for a subset of at most $k$ columns whose span provides a good approximation to the full matrix. Formally, for each subset $C\subseteq[n]$ with $|C|\le k$, let $\Pi_C$ denote the orthogonal projection onto $\operatorname{span}\{x_j:j\in C\}$. The column subset selection problem~\cite{guruswami2012optimal, muthukrishnan, boutsidis2014near} can be expressed as
\begin{equation}\label{eq:basic-css}
\text{Classic CSS}(X, k): \qquad \min_{C\subseteq[n],\,|C|\le k}\bigl\|(I-\Pi_C)X\bigr\|_F.
\end{equation}
We will consider a column-wise $\ell_p$ error version of the problem, where the goal is
\begin{equation}\label{eq:general-css}
\text{CSS}_{2,p}(X, k): \qquad   \min_{C\subseteq[n],\,|C|\le k}\bigl\|(I-\Pi_C)X\bigr\|_{2,p}. 
\end{equation}

Here we use the notation that for a matrix $Y= [y_1, y_2, \dots, y_n]$, $\quad \| Y\|_{2,p} := \left( \sum_{i=1}^n \|y_i\|_2^p \right)^{1/p}$. In other words, we wish to minimize the $\ell_p$ norm of the vector of residual error lengths, after projecting the columns of $X$ onto the span of the selected columns. When $p=\infty$, the goal thus becomes to choose a set of columns so that the approximation error of \emph{all} the other columns is minimized.

\section{From Graph Augmentation to Column Subset Selection} \label{sec: reductions}

This section establishes the sequence of reductions described in Section~\ref{sec:results}, connecting graph augmentation problems to CSS with appropriate objectives.
We begin with a straightforward comparison between single-source objectives and the global objectives for the Kirchhoff index and the resistance diameter. (This step was also used in~\cite{yalamanchiliclustering}; we defer the proofs to Appendix~\ref{app:reductions-1})

\begin{lemma} \label{lem:kirchoff_single_source}
For any vertex $s\in V$, let $R_{G}(s)=\sum_{v\in V}R_{G}(s,v)$ denote the single-source Kirchhoff objective from $s$ in $G$. Then the Kirchhoff index of $G$ satisfies
\begin{equation*}
    \kirch_{G}\le n \cdot R_{G}(s).
\end{equation*}
\end{lemma}

\begin{lemma}\label{lem:diameter_single_source}
For any vertex $s\in V$, let $\diam_{G}(s)=\max_{v\in V}R_{G}(s,v)$ denote the resistance radius from vertex $s$ in $G$. Then the resistance diameter of $G$ satisfies
\begin{equation*}
    \diam_{G}\le 2 \cdot \diam_{G}(s).
\end{equation*}
\end{lemma}

The lemmas above allow us to focus on the single-source objective. We
next show the connection between single-source edge-augmentation problems and
source-constrained \CVSSUM{} and \CVSMAX{} (see Section~\ref{subsec:central-vertex-selection}). These central-vertex
selection problems will subsequently be expressed as column subset selection
objectives. The following lemmas establish the first of these connections.

\begin{lemma} \label{lem:summation_edge_reduction}
    Let $G=(V,E)$ be a connected graph and fix $s\in V$.
    \begin{enumerate}
    \item For any edge set $F\subseteq V^2$ with $|F|\le t$, let $C$ be the
    set of endpoints of the edges in $F$. Then $|C|\le 2t$ and
    \begin{equation} \label{eq:set_sum_opt}
        \sum_{v\in V}R_G(\{s\}\cup C,v)
        \le R_{G\cup F}(s).
    \end{equation}
    \item Conversely, for any $C\subseteq V\setminus\{s\}$ with $|C|\le t$, let
    $E_C=\{(s,v):v\in C\}$. Then $|E_C|\le t$ and
    \begin{equation} \label{eq:rev_sum_opt}
        R_{G\cup E_C}(s)
        \le \sum_{v\in V}R_G(\{s\}\cup C,v)+(n-1).
    \end{equation}
    \end{enumerate}
\end{lemma}

\begin{proof}
    For the first direction, we start by comparing the set-vertex effective resistance $R_G(\{s\}\cup C,v)$ with the vertex-wise effective resistance $R_{G \cup F}(s,v)$. Computing $R_G(\{s\}\cup C,v)$ short-circuits all vertices in $\{s\}\cup C$; equivalently, this can be viewed as adding zero-resistance connections between every pair of vertices in this set. One can realize each such zero-resistance connection as the limit of adding infinitely many parallel unit-resistance edges. Since every edge in $F$ has both endpoints in $\{s\}\cup C$, the short-circuited network contains, in this limiting sense, all the edge additions in $G\cup F$ and possibly many more. Thus by monotonicity of effective resistance under edge additions, 
    \[
    R_{G}(\{s\} \cup C,v) \le  R_{G \cup F}(s,v).
    \]
    Summing over all $v$ gives
    \begin{equation} \label{eq:centrality_sum}
    \sum_v R_{G} (\{s\} \cup C,v)
    \le R_{G\cup F}(s),
    \end{equation}
    which proves \eqref{eq:set_sum_opt}.

    For the converse, we start by comparing $R_{G \cup E_C}(s,v)$ with $R_G(\{s\} \cup C,v)$. Fix a vertex $v$, and let $f^{*}$ be a minimum-energy unit flow from $v$ to the set $\{s\}\cup C$ in $G$. Then from equation \ref{eq:set-resistance-flow}
    \[
    \mathcal{E}(f^{*}) = R_{G} (\{s\} \cup C,v).
    \]
    We extend $f^{*}$ to create a new unit flow $f$ from $v$ to $s$ in $G\cup E_C$ by routing the flow that reaches each vertex $c_i\in C$ through the added edge $(s,c_i)$, as illustrated in Figure~\ref{fig:flow-energy}. If $f_i$ is the amount of flow routed through $(s,c_i)$, then the energy of $f$ is
    \[
    \mathcal{E}(f) = \sum_{c_i\in C} f_i ^2 + R_{G} (\{s\} \cup C,v).
    \]
    
    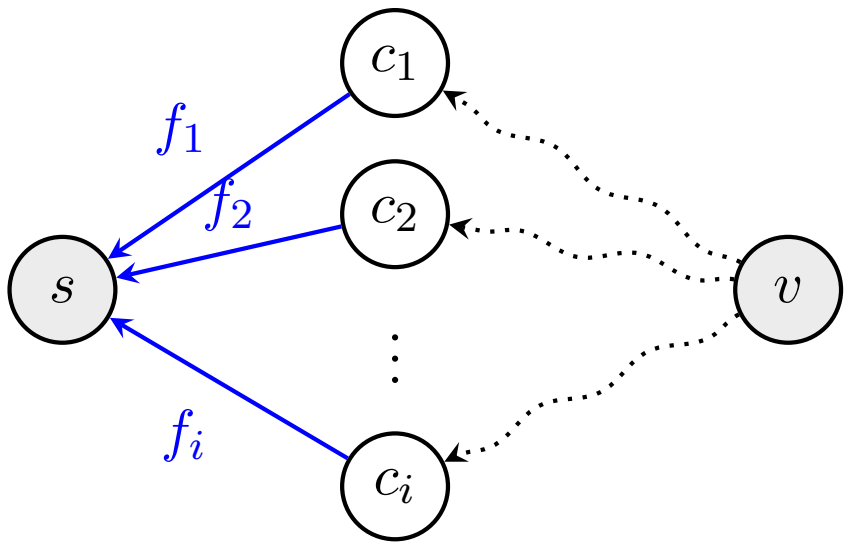
\begin{figure}[t]
    \centering
    \begin{tikzpicture}[
        vertex/.style={circle,draw,thick,minimum size=7mm,inner sep=0pt},
        terminal/.style={circle,draw,thick,fill=gray!15,minimum size=7mm,inner sep=0pt},
        source edge/.style={thick,blue,->,>=stealth},
        wavy flow/.style={thick,dotted,decorate,decoration={snake,amplitude=0.5mm,segment length=8mm},->,>=stealth}
    ]
        \node[terminal] (s) at (0,0) {$s$};
        \node[vertex] (c1) at (2.2,1.5) {$c_1$};
        \node[vertex] (c2) at (2.2,0.5) {$c_2$};
        \node (dots) at (2.2,-0.35) {$\vdots$};
        \node[vertex] (c_i) at (2.2,-1.3) {$c_{i}$};
        \node[terminal] (v) at (4.8,0) {$v$};

        \draw[source edge] (c1) -- node[above left] {$f_1$} (s);
        \draw[source edge] (c2) -- node[above] {$f_2$} (s);
        \draw[source edge] (c_i) -- node[below left] {$f_{i}$} (s);

        \draw[wavy flow] (v) -- (c1);
        \draw[wavy flow] (v) -- (c2);
        \draw[wavy flow] (v) -- (c_i);
    \end{tikzpicture}
    \caption{Flow $f$ obtained by extending $f^{*}$ (dotted) with additional flow on the blue edges $(s,c_i)$.}
    \label{fig:flow-energy}
\end{figure}

\noindent Since $f_i \ge 0$ for all $i$ and $\sum_i f_i =1$, we have
    \[
    \mathcal{E}(f) = \bigl(\sum_{c_i\in C} f_i ^2\bigr) + R_{G} (\{s\} \cup C,v) \le \bigl(\sum_{c_i\in C} f_i \bigr)^2 + R_{G} (\{s\} \cup C,v) \le 1+ R_{G} (\{s\} \cup C,v).
    \]
    By Thomson's principle in equation \ref{eq:thomson's},
    \[
    R_{G \cup E_C}(s,v) \le \mathcal{E}(f) \le 1+ R_{G} (\{s\} \cup C,v).
    \]
    Summing over all $v\in V-\{s\}$ gives
    \[
    R_{G\cup E_C}(s) \le (n-1) + \sum_v R_{G} (\{s\} \cup C,v),
    \]
    proving \eqref{eq:rev_sum_opt} and completing the proof.

    Here and throughout, $G\cup F$ denotes ordinary set union of edge sets:
    an edge in $F\cap E$ is already present in $G$ and is not added again as
    a parallel edge. The first part of the proof uses only the endpoint set
    $C$, while the flow in the second part uses each edge $(s,c)$ only once,
    whether it is new or already belongs to $E$.
   \end{proof}

\begin{lemma} \label{lem:diamter_edge_reduction}
    Let $G=(V,E)$ be a connected graph and fix $s\in V$.
    \begin{enumerate}
    \item For any edge set $F\subseteq V^2$ with $|F|\le t$, let $C$ be the
    set of endpoints of the edges in $F$. Then $|C|\le 2t$ and
    \begin{equation} \label{eq:set_diam_opt}
        \max_{v\in V}R_G(\{s\}\cup C,v)
        \le \diam_{G\cup F}(s).
    \end{equation}
    \item Conversely, for any $C\subseteq V\setminus\{s\}$ with $|C|\le t$,
    let $E_C=\{(s,v):v\in C\}$. Then $|E_C|\le t$ and
    \begin{equation} \label{eq:rev_diam_opt}
        \diam_{G\cup E_C}(s)
        \le \max_{v\in V}R_G(\{s\}\cup C,v)+1.
    \end{equation}
    \end{enumerate}
\end{lemma}
The proof follows along the lines of Lemma~\ref{lem:summation_edge_reduction} and is deferred to Appendix~\ref{app:edge-reduction}. As the final step in the reduction, we show that the objectives of the source-constrained \CVSSUM{} and \CVSMAX{} problems
can be written as column subset selection objectives under suitable norms, as
in equation \ref{eq:general-css}. Consequently, approximation algorithms for
the corresponding column subset selection objectives immediately yield
approximation algorithms for \CVSSUM{} and \CVSMAX{} problems. 

\begin{lemma}\label{lem:centalvertices_link_css_summation}
\label{lem:centalvertices_link_css_diamter}
    Fix a source vertex $s\in V$. Let $M=\lap_{-s}$ be the grounded
    Laplacian obtained by deleting the row and column corresponding to $s$
    from $\lap_G$, and factor $M^{-1}=B^\top B$. For every set $P \subseteq V\setminus \{s\}$ of size  $t$, source-constrained \CVSSUM{} problem and the Frobenius error CSS on $B$ have identical objective values. I.e.,
    \[
        \sum_{v\in V}R_G(\{s\}\cup P,v)
        =
        \left\|(I-\Pi_P)B\right\|_F^2,
    \]
    where $\Pi_P$ is the projection matrix onto the span of columns $P$. Similarly, the source-constrained \CVSMAX{} problem and the $\ell_{(2,\infty)}$-norm CSS on $B$ have identical objective values, i.e.,
    \[
        \max_{v\in V}R_G(\{s\}\cup P,v)
        =
        \left\|(I-\Pi_P)B\right\|_{(2,\infty)}^2.
    \]
\end{lemma}

\noindent {\bf Remark.}  Because the objective values are preserved for all subsets $P$, the lemma proves that the corresponding minimization problems are equivalent, and approximation guarantees are preserved in both directions. On a technical note, the Lemma also uses the fact that the grounded Laplacian $\lap_s$ is positive definite $\forall s$, and is thus invertible; this holds because the graph is connected.

\begin{proof}
    Fix a feasible set $P\subseteq V\setminus\{s\}$ and let
    $Q=V\setminus(P\cup\{s\})$. For every $v\in Q$, the definition of
    set-vertex effective resistance from equation \ref{eq:set-resistance-laplacian} gives
    \begin{equation} \label{eq:block_laplacian}
        R_G(\{s\}\cup P,v)=e_v^\top M_{QQ}^{-1}e_v.
    \end{equation}

    \noindent Let $K=M^{-1}$ and partition $M$ and $K$ according to
    $V\setminus\{s\}=P\cup Q$:
    \[
        M=
        \begin{bmatrix}
            M_{PP} & M_{PQ}\\
            M_{QP} & M_{QQ}
        \end{bmatrix},
        \qquad
        K=
        \begin{bmatrix}
            K_{PP} & K_{PQ}\\
            K_{QP} & K_{QQ}
        \end{bmatrix}.
    \]
    To compute $K^{-1}$, apply the block-matrix inversion formula using the
    Schur complement of $K_{PP}$ in $K$. Since $K^{-1}=M$, the $QQ$-block of
    the inverse satisfies (see, e.g., \cite{golub2013matrix})
    \[
        M_{QQ}
        =\left(K_{QQ}-K_{QP}K_{PP}^{-1}K_{PQ}\right)^{-1}.
    \]
    Taking inverses gives
    \[
        M_{QQ}^{-1}
        =K_{QQ}-K_{QP}K_{PP}^{-1}K_{PQ}.
    \]
    Writing $B=[B_P\ B_Q]$ and using $K=B^\top B$, we obtain
    \begin{align*}
        M_{QQ}^{-1}
        &=B_Q^\top B_Q
          -B_Q^\top B_P(B_P^\top B_P)^{-1}B_P^\top B_Q\\
        &=B_Q^\top(I-\Pi_P)B_Q.
    \end{align*}
    Using this together with equation \ref{eq:block_laplacian} gives, for every $v\in Q$,
    \[
        R_G(\{s\}\cup P,v) = e_v^\top B_Q^\top(I-\Pi_P)B_Q e_v
        =b_v^\top(I-\Pi_P)b_v
        =\left\|(I-\Pi_P)b_v\right\|_2^2,
    \]
    where $b_v$ is the column of $B$ indexed by $v$. For
    $v\in P\cup\{s\}$, the set-vertex resistance is zero; moreover,
    $(I-\Pi_P)b_v=0$ for every $v\in P$, and $B$ has no column indexed by
    $s$. Hence, summing the common per-vertex identity yields
    \[
        \sum_{v\in V}R_G(\{s\}\cup P,v)
        =
        \sum_{v\in V\setminus\{s\}}
        \left\|(I-\Pi_P)b_v\right\|_2^2
        =
        \left\|(I-\Pi_P)B\right\|_F^2,
    \]
    while taking its maximum yields
    \[
        \max_{v\in V}R_G(\{s\}\cup P,v)
        =
        \max_{v\in V\setminus\{s\}}
        \left\|(I-\Pi_P)b_v\right\|_2^2
        =
        \left\|(I-\Pi_P)B\right\|_{(2,\infty)}^2.
    \]
\end{proof}

\section{Algorithms for Column Subset Selection} \label{sec:css}

We now present our results on column subset selection under the $\ell_{(2, q)}$ objective as defined in Section~\ref{sec:prelims:css}. Our algorithms for minimizing the Kirchhoff index  (Theorem~\ref{thm:kirchhoff-edge-augmentation})  use $q=2$, while the algorithm for minimizing resistance diameter (Theorem~\ref{thm:resdiameter-edge-augmentation}) uses $q=\infty$. We cover those cases first, and then move to the case of general $q\ge 2$.

\subsection{Frobenius norm objective}

The $q=2$ setting corresponds to column selection to minimize the Frobenius norm of the error (or residual) matrix, as discussed in Section~\ref{sec:prelims:css}. The problem has a rich history, e.g., 
\citep{guruswami2012optimal,boutsidis2014near,deshpande2010efficient,wang2006matrix,deshpande2006adaptive,frieze2004fast}. The following theorem states the best-known approximation algorithm for this problem and the guarantee it provides.

\begin{theorem}[\cite{guruswami2012optimal}] \label{thrm:guruswamy}
Let $\Delta^*$ be the minimum value of $\| (I - \Pi_S) X\|_F^2$ over all rank-$r$ projection matrices $\Pi_S$. Then for any $m\ge r$, there is a polynomial-time algorithm that returns a set $C$ of $m$ columns such that
\begin{equation}
    \|(I-\Pi_C) X\|_F^2
    \le
    \left(\frac{m+1}{m-r+1} \right)\Delta^{*}.
\end{equation}
\end{theorem}

This guarantee is stronger than a direct comparison with the best $r$ columns, since $\Delta^*$ is defined using all rank-$r$ projections. 

\subsection{\texorpdfstring{$(2,\infty)$-norm objective}{(2, infinity)-norm objective}} \label{sec:css_linf}

We now develop an analog of Theorem~\ref{thrm:guruswamy} for
$\ell_{(2,\infty)}$-norm column subset selection, that
selects at most $(1+\epsilon)r$ columns and achieves an
$O(1/\epsilon^2)$ approximation relative to the best arbitrary
$r$-dimensional subspace. We also show that this algorithm is in asymptotically tight by constructing an example where that $(1/\epsilon^2)$ dependence is unavoidable (Theorem \ref{thm:linf-css-tightness}).

The algorithm itself is extremely simple: it first guesses the optimum objective value $\Delta$ (see the Lemma below for the definition), and constructs the regularized determinant potential function $\det \left( \Delta I_d + \sum_{j \in J} x_j x_j^T \right)$. Using one-swap local search, the algorithm finds a subset $J$ of the prescribed size that maximizes the potential.\footnote{Throughout the paper, we assume that local search finds the \emph{exact} maximizer; in practice, one would stop local search once the objective improvement is smaller than a $(1+\eta)$ factor, for a small enough $\eta$. Our arguments extend directly to this case, but to keep the analysis clean, we omit the details.} The bulk of our contribution thus lies in the analysis; the argument follows the general outline found in the works of~\cite{madan2019combinatorial,bhaskara2023tight}, but we face one significant challenge: in these works, it is crucial that the size of the chosen set, $|J|$, be $\ge d$, the dimension. In our case, this need not hold at all! We show that the ridge term $(\Delta I_d)$ helps us overcome this, for the appropriate guess of $\Delta$. 

ext consider the column subset selection objective needed for the resistance diameter problem. Unlike the Frobenius-norm objective, which controls the total squared projection error, the $\ell_{(2,\infty)}$ norm controls the worst residual norm over all columns.

\begin{algorithm}[H]
\caption{$\ell_{(2,\infty)}$ Column Subset Selection via Local Search}
\label{alg:linf-css}
\begin{algorithmic}[1]
\State \textbf{Input:} $X=[x_1,\ldots,x_n]\in\mathbb{R}^{d\times n}$, budget $r$, and accuracy parameter $\epsilon,\delta$.
\State Let $\Delta_{min}$ and $\Delta_{max}$ be the smallest and largest possible values of the optimal solution.
\State $\Delta^{*}\gets \Delta_{\max}$, \quad $J^\star\gets\emptyset$.
\While{$\Delta_{\max}>(1+\delta)\Delta_{\min}$}
    \State $\Delta\gets (\Delta_{\min}+\Delta_{\max})/2$.
    \State Run local search with one swap to find set $J_{\Delta}$ that maximizes the following determinant
    \[
        J_\Delta =
        \argmax_{J\subseteq[n],\,|J|\le (1+\epsilon)r}
        \det\!\left(
        \Delta I_d+\sum_{j\in J}x_jx_j^\top
        \right).
    \]
    \State Let $C_\Delta=\{x_j:j\in J_\Delta\}$.
    \State Compute
    \[
        R_\Delta=
        \bigl\|X-\Pi_{\mathrm{span}(C_\Delta)}X\bigr\|_{(2,\infty)} ^2.
    \]
    \If{$R_\Delta\le (\frac{1+3\epsilon+\epsilon^2}{\epsilon^2})\Delta$}
        \State $\Delta^{*}\gets \Delta$
        \State $J^\star\gets J_\Delta$
        \State $\Delta_{\max}\gets \Delta$
    \Else
        \State $\Delta_{\min}\gets \Delta$
    \EndIf
\EndWhile
\State \Return set of columns $C^\star=\{x_j:j\in J^\star\}$.
\end{algorithmic}
\end{algorithm}
    
To prove the guarantee of Algorithm \ref{alg:linf-css}, we first prove the following rounding lemma. It shows that if there exists an $r$-dimensional subspace with worst-column residual at most $\Delta$, then local search can find a small set of columns whose span achieves a comparable worst-column residual. 

\begin{lemma}[Regularized determinant column rounding]\label{lem:det-rounding}
Given a matrix $X=[x_1,\ldots,x_n]\in\mathbb{R}^{d\times n}$, suppose there exists an $r$-dimensional subspace $B\subseteq\mathbb{R}^d$ such that
\begin{equation}\label{eq:residual}
    \|(I_d-\Pi_{B})x_i\|_2^2\le \Delta
    \qquad \forall i\in[n].
\end{equation}
Let $J^*\subseteq[n]$ be the solution obtained by running the local search algorithm with one-swap updates for the following regularized determinant maximization problem:
\begin{equation}\label{eq:potentialfunction}
    \max_{J\subseteq[n],\, |J| = (1+\epsilon)r}
    \det\left(\Delta I_d+\sum_{j\in J}x_jx_j^\top\right).
\end{equation}
Then the subspace $F=\spanop\{x_j:j\in J^*\}$ satisfies
\begin{equation}\label{eq:approxresidual}
    \|(I_d-\Pi_F)x_i\|_2^2
    \le
    \left(\frac{1+3\epsilon+\epsilon^2}{\epsilon^2}\right)\Delta
    \qquad \forall i\in[n].
\end{equation}
\end{lemma}

\begin{proof}
Let $T=B^\perp$ be the subspace perpendicular to $B$ in $\mathbb{R}^d$. Thus $\Pi_T=I_d-\Pi_B$. Using the orthogonal decomposition with respect to $B\oplus T$, write each column $x_i$ as
\[
    x_i=b_i+t_i,
    \qquad b_i\in B,\quad t_i\in T,
\]
where $b_i$ and $t_i$ are the components of $x_i$ along the subspaces $B$ and $T$, respectively. By the assumption in \eqref{eq:residual}, the component orthogonal to $B$ satisfies
\begin{equation}\label{eq:finalresidual}
    \|t_i\|_2^2
    =\|\Pi_Tx_i\|_2^2
    =\|(I_d-\Pi_B)x_i\|_2^2
    \le \Delta
    \qquad \forall i\in[n].
\end{equation}

For any set $J\subseteq[n]$ with $|J|= (1+\epsilon)r$, define the regularized determinant potential
\[
    \phi(J)=\det(M_J),
    \qquad
    M_J=\Delta I_d+\sum_{j\in J}x_jx_j^\top.
\]
The local search algorithm performs one-swap updates on $J$ until this potential cannot be increased, and returns the locally optimal set $J^*$ used in the lemma statement. The rest of the proof shows that the span of the columns indexed by this set $J^*$ satisfies the residual guarantee in \eqref{eq:approxresidual}.

First, for any fixed set $J\subseteq[n]$, define the leverage score of a vector $x_i$ with respect to $M_J$ as
\[
    \ell_i=x_i^\top M_J^{-1}x_i.
\]
We now prove that every set $J$ of size $q\ge r$ contains at least one column whose leverage score is sufficiently small. This is the key new step in our argument, and it crucially uses the fact that the vectors $\{x_i\}$ can be approximated by a rank $r$ space up to error $\Delta$, which is also the correct ``guess'' for the ridge coefficient.

\begin{observation}\label{obs:leveragescores}
For any $J\subseteq[n]$ with $|J|=q\ge r$, there exists $p\in J$ such that
\[
    \ell_p=x_p^\top M_J^{-1}x_p
    \le
    \frac{r}{q}+\frac{q-r}{2q-r}.
\]
\end{observation}

\begin{proof}
Let $X_J=[x_i]_{i\in J}$, $B_J=[b_i]_{i\in J}$, and $T_J=[t_i]_{i\in J}$. Since $x_i=b_i+t_i$ for every $i\in J$, we have
\[
    X_J=B_J+T_J,
    \qquad
    X_JX_J^\top=\sum_{i\in J}x_ix_i^\top.
\]
Moreover, since $B$ and $T=B^\perp$ are orthogonal, the cross terms vanish, and hence
\begin{equation}\label{eq:orthogonality}
    X_J^\top X_J
    =(B_J+T_J)^\top(B_J+T_J)
    =B_J^\top B_J+T_J^\top T_J.
\end{equation}

We first compute the sum of leverage scores over all columns indexed by $J$. Using the definition of $M_J$ and the cyclic property of trace,
\[
\begin{aligned}
    \sum_{i\in J}\ell_i =\sum_{i\in J}x_i^\top M_J^{-1}x_i =\Tr\!\left(M_J^{-1}\sum_{i\in J}x_ix_i^\top\right) =\Tr\!\left[(\Delta I_d+X_JX_J^\top)^{-1}X_JX_J^\top\right].
\end{aligned}
\]
Let $\lambda_1,\ldots,\lambda_q$ denote the nonzero eigenvalues of $X_JX_J^\top$, counted with multiplicity and padded with zeros if necessary. Write the spectral decomposition $X_JX_J^\top=\sum_{a=1}^{q}\lambda_a u_au_a^\top$,
and complete the eigenvectors to an orthonormal basis $u_1,\ldots,u_d$ of $\mathbb{R}^d$, so that $I_d=\sum_{a=1}^{d}u_au_a^\top$. Then
\[
\begin{aligned}
    \Tr\!\left[(\Delta I_d+X_JX_J^\top)^{-1}X_JX_J^\top\right]
    &=\Tr\!\left[\sum_{a=1}^{q}\frac{\lambda_a}{\Delta+\lambda_a}u_au_a^\top\right] 
    =\sum_{a=1}^q \frac{\lambda_a}{\Delta+\lambda_a}.
\end{aligned}
\]
Equivalently, since $X_JX_J^\top$ and $X_J^\top X_J$ have the same nonzero eigenvalues,
\[
    \sum_{i\in J}\ell_i = Tr\!\left[(\Delta I_d+X_JX_J^\top)^{-1}X_JX_J^\top\right]
    =\Tr\!\left[(\Delta I_q+X_J^\top X_J)^{-1}X_J^\top X_J\right] = \sum_{a=1}^q \frac{\lambda_a}{\Delta+\lambda_a}.
\]
Now let $\mu_1,\ldots,\mu_q$ be the eigenvalues of $T_J^\top T_J$. Since $B$ has dimension $r$, the matrix $B_J^\top B_J$ has rank at most $r$ and can be written as a sum of at most $r$ rank-one positive semidefinite matrices. Applying Cauchy's interlacing theorem to \eqref{eq:orthogonality} gives
\[
    \lambda_a\le \mu_{a-r}
    \qquad \text{for } a>r.
\]
Therefore, using $\lambda_a/(\Delta+\lambda_a)\le 1$ for the first $r$ terms and the monotonicity of $f(x)=x/(\Delta+x)$ for the remaining terms,
\[
\begin{aligned}
    \sum_{i\in J}\ell_i
    =\sum_{a=1}^q\frac{\lambda_a}{\Delta+\lambda_a} 
    \le r+\sum_{a=r+1}^q\frac{\lambda_a}{\Delta+\lambda_a} 
    \le r+\sum_{a=1}^{q-r}\frac{\mu_a}{\Delta+\mu_a}.
\end{aligned}
\]
The function $f(x)=x/(\Delta+x)$ is concave for $x\ge 0$, so Jensen's inequality gives
\begin{equation} \label{eq:jensons_ineq}
   \sum_{i\in J}\ell_i
    \le
    r+(q-r)\frac{\left(\sum_{a=1}^{q-r}\mu_a\right)/(q-r)}{\Delta+\left(\sum_{a=1}^{q-r}\mu_a\right)/(q-r)}. 
\end{equation}  
By \eqref{eq:finalresidual}, the eigenvalues of $T_J^\top T_J$ satisfy
\[
    \sum_{a=1}^{q}\mu_a
    =\Tr(T_J^\top T_J)
    =\sum_{i\in J}\|t_i\|_2^2
    \le q\Delta.
\]
In particular, $\sum_{a=1}^{q-r}\mu_a\le q\Delta$. Since $f(x)=x/(\Delta+x)$ is increasing, substituting this upper bound into equation \ref{eq:jensons_ineq} yields
\[
\begin{aligned}
    \sum_{i\in J}\ell_i
    &\le r+(q-r)\frac{(q\Delta)/(q-r)}{\Delta+(q\Delta)/(q-r)} \
    &= r+\frac{q(q-r)}{2q-r}.
\end{aligned}
\]
Finally, by the pigeonhole principle applied to the average of the $q$ leverage scores, there exists some $p\in J$ such that
\[
    \ell_p\le \frac{1}{q}\left(r+\frac{q(q-r)}{2q-r}\right)
    =\frac{r}{q}+\frac{q-r}{2q-r}.
\]
\end{proof}

Now choose $J=J^*$, where $J^*$ is the solution returned by the local search algorithm for maximizing the regularized determinant objective \eqref{eq:potentialfunction} with $|J^*|=(1+\epsilon)r$. Applying Observation \ref{obs:leveragescores} with $q=(1+\epsilon)r$, there exists $p\in J^*$ such that
\begin{equation}\label{eq:l_inf_midcal}
    \ell_p
    \le
    \frac{r}{r(1+\epsilon)}+\frac{r(1+\epsilon)-r}{2r(1+\epsilon)-r}
    =
    \frac{1}{1+\epsilon}+\frac{\epsilon}{1+2\epsilon}
    <1.
\end{equation}

We next bound the leverage score
\[
    \ell_i=x_i^\top M_{J^*}^{-1}x_i
\]
for every $i\notin J^*$. By local optimality, removing the special column $p\in J^*$ and adding any column $i\notin J^*$ cannot increase the determinant. Hence
\[
    \det(M_{J^*}-x_px_p^\top+x_ix_i^\top)\le \det(M_{J^*}).
\]
By the Sherman--Morrison formula (following \cite{madan2019combinatorial}),
\[
    \frac{\det(M_{J^*}-x_px_p^\top+x_ix_i^\top)}{\det(M_{J^*})}
    =(1-\ell_p)(1+\ell_i)+(x_p^\top M_{J^*}^{-1}x_i)^2
    \le 1.
\]
Since $(x_p^\top M_{J^*}^{-1}x_i)^2\ge 0$, $\ell_p<1$, and $\ell_i\ge 0$, it follows that
\[
    (1-\ell_p)(1+\ell_i)\le 1
    \qquad\Longrightarrow\qquad
    \ell_i\le \frac{\ell_p}{1-\ell_p}.
\]
Combining this with \eqref{eq:l_inf_midcal}, and using the fact that $f(x)=x/(1-x)$ is increasing on $(0,1)$, gives
\begin{equation}\label{eq:outerleverage}
    \ell_i
    \le
    \frac{\frac{1}{1+\epsilon}+\frac{\epsilon}{1+2\epsilon}}{1-\left(\frac{1}{1+\epsilon}+\frac{\epsilon}{1+2\epsilon}\right)}
    \le
    \frac{1+3\epsilon+\epsilon^2}{\epsilon^2}
    \qquad \forall i\notin J^*.
\end{equation}

The following standard lemma lets us go from a leverage-score bound to the desired bound on the norm of the residual. (Proof in Appendix~\ref{app:prop44}.)

\begin{proposition}\label{prop:leverage-score-residual}
For any $J\subseteq[n]$, let $S=\spanop\{x_j:j\in J\}$. If, for some $\tau\ge 0$,
\[
    x_i^\top\left(\Delta I_d+\sum_{j\in J}x_jx_j^\top\right)^{-1}x_i\le \tau,
\]
then
\[
    \|(I_d-\Pi_S)x_i\|_2^2\le \tau\Delta.
\]
\end{proposition}

Now apply Proposition \ref{prop:leverage-score-residual} with $J=J^*$ and $\tau=\frac{1+3\epsilon+\epsilon^2}{\epsilon^2}$,
as given by \eqref{eq:outerleverage}. For every $i\notin J^*$, this gives
\[
    \|(I_d-\Pi_F)x_i\|_2^2
    \le
    \left(\frac{1+3\epsilon+\epsilon^2}{\epsilon^2}\right)\Delta.
\]
For every $i\in J^*$, we have $x_i\in F$, so $\|(I_d-\Pi_F)x_i\|_2^2=0$. Combining the two cases, for all $i\in[n]$,
\[
    \|(I_d-\Pi_F)x_i\|_2^2
    \le
    \left(\frac{1+3\epsilon+\epsilon^2}{\epsilon^2}\right)\Delta.
\]
This completes the proof of the lemma.
\end{proof}

We now obtain the final guarantee for Algorithm \ref{alg:linf-css}. The main ingredient here is to show that the procedure for guessing $\Delta$ behaves well; we defer this argument to Appendix~\ref{app:thrm:final_thrm_linf}.

\begin{theorem}\label{thrm:final_thrm_linf_continuous}
Given a matrix $X=[x_1,\ldots,x_n]\in\mathbb{R}^{d\times n}$, a budget $r$, and accuracy parameters $\epsilon,\delta>0$, let $\Delta^*$ denote the smallest possible squared $\ell_{(2,\infty)}$-norm error of the residual matrix obtained by projecting $X$ onto a subspace of dimension at most $r$, namely
\[
    \Delta^*
    =
    \min_{\substack{B\subseteq\mathbb{R}^d\\ \dim(B)\le r}}
    \max_{i\in[n]}\left\|(I_d-\Pi_B)x_i\right\|_2^2 =  \min_{\substack{B\subseteq\mathbb{R}^d\\ \dim(B)\le r}} \left\|(I_d-\Pi_{B})X\right\|_{(2,\infty)}^2.
\]
Then Algorithm \ref{alg:linf-css} returns a set of columns $C \subseteq \{x_i\}_{i \in [n]}$ with $|C|\le (1+\epsilon)r$ such that
\[
    \left\|(I_d-\Pi_{\spanop{(C)}})X\right\|_{(2,\infty)}^2
    \le
    \left(\frac{1+3\epsilon+\epsilon^2}{\epsilon^2}\right)(1+\delta)\Delta^*.
\]
\end{theorem}

As noted earlier, Theorem~\ref{thrm:final_thrm_linf_continuous} shows that the set output by the algorithm is competitive with the \emph{best} $r$-dimensional subspace of $\R^d$, not just spaces spanned by $r$-tuples of the given vectors. This is analogous to the results for CSS with Frobenius error. 

\subsection{Tightness of Theorem~\ref{thrm:final_thrm_linf_continuous}}

It turns out that the bound of Theorem~\ref{thrm:final_thrm_linf_continuous} is asymptotically tight: we now show that there exists a set of vectors $X$ such that (i) for some $r$-dimensional subspace $B$, $\| \Pi_B^\perp x_i\|^2 \le \Delta$ for all $x_i \in X$, (ii) for any subset $C$ of $r' \le (1+\eps) r$ columns, one of the vectors in $X$ has a projection $\Omega \left( \tfrac{1}{\eps^2} \right) \cdot \Delta$ orthogonal to the span of $T$.

The construction is organized into $m=t+1$ mutually orthogonal blocks. In
each block, we place $\ell+1$ vectors whose main components form a regular
simplex in an $\ell$-dimensional subspace, and give all of them the same small
component $\alpha z_b$ in a new orthogonal direction. The direct sum of the
simplex subspaces has dimension $m\ell=r$ and leaves only the small
$\alpha z_b$ component as residual, so it provides a good continuous
benchmark. On the other hand, the construction has exactly $r+t+1$ columns.
Thus, a solution selecting at most $r+t$ columns must omit at least one
column. Within the block containing that omitted column, the remaining
simplex vectors cannot reproduce it without amplifying the shared orthogonal
perturbation. Lemma~\ref{lem:single-block-residual} computes this residual
exactly; for sufficiently small $\alpha$, the resulting gap scales as
$(\ell+1)^2=(1+r/(t+1))^2$  (Choosing $t = r \cdot \epsilon$ completes the proof). The following theorem formalizes this separation.  (For the detailed proof, see Appendix~\ref{app:linf-css-tightness}.)

\begin{theorem}\label{thm:linf-css-tightness}
For fixed integers $r,t\ge 0$ with $r'=r+t$ and $m:=t+1$ dividing $r$, there exists a matrix $X=[x_1,\ldots,x_n]$ such that
\[
\frac{
    \displaystyle
    \min_{\substack{C\subseteq[n]\\ |C|\le r+t}}
    \left\|
        \left(I_d-\Pi_{\spanop\{x_j:j\in C\}}\right)X
    \right\|_{(2,\infty)}^2
}{
    \displaystyle
    \min_{\substack{B\subseteq\mathbb{R}^d\\ \dim(B)\le r}}
    \left\|
        \left(I_d-\Pi_B\right)X
    \right\|_{(2,\infty)}^2
}
\ge\left(1+\frac{r}{t+1}\right)^2 .
\]
In particular, when $t=\epsilon \cdot r$, selecting at most $(1+\epsilon)r$ columns cannot guarantee an $o(\frac{1}{\epsilon^{2}})$ approximation with respect to the optimal $r$-dimensional subspace in squared $\ell_{(2,\infty)}$ error.
\end{theorem}

\subsection{\texorpdfstring{General $\ell_{(2,q)}$ norm objective}{General (2,q)-norm objective}} \label{subsec:l_q norm}

Finally, we extend the approach developed in Section~\ref{sec:css_linf} to the case of general $\ell_{(2,q)}$ errors, for $q\ge 2$. The
main challenge is that the objective now aggregates the residuals of all
columns, thus the optimum objective value may be small even though some of the columns have a large residual error. We give an algorithm that first solves a convex program to compute approximate residuals, and then work with a residual-based \emph{rescaling} of the columns. This lets us use the proof from the case of $q=\infty$.

We begin with a lemma that introduces the convex program of interest and shows how to round it with a slight loss in dimension. 

\begin{lemma}\label{lem:sdp_thresholding}
Given a matrix $X=[x_1,\dots,x_n]\in\mathbb{R}^{d\times n}$ and a budget $k\le n$.
Let $S^*$ be an optimal $k$-dimensional subspace minimizing the $\ell_{(2,q)}$ norm of the residual matrix with $q \ge 2$, namely
\[
    S^*=
    \argmin_{S\subseteq\mathbb{R}^d,\ \dim(S)\le k}
    \|(I-\Pi_S)X\|_{(2,q)}^2,
\]
where $\Pi_S$ denotes the orthogonal projection onto $S$. Then the SDP in
equation \ref{eq:sdp} admits an efficient rounding algorithm that returns a subspace $\hat{S}$
with $\dim(\hat{S})\le (1+\epsilon)k$ and
\[
    \|(I-\Pi_{\hat{S}})X\|_{(2,q)}^2
    \le
    \left(1+\frac{1}{\epsilon}\right)
    \|(I-\Pi_{S^*})X\|_{(2,q)}^2.
\]
\end{lemma}

\begin{proof}
First, we write an SDP formulation for the problem with relaxed constraints as:
\begin{equation}\label{eq:sdp}
\begin{aligned}
    \min_{Y,\tau_i}\quad
    & \left(\frac{\sum_{i=1}^{n}\tau_i^{q/2}}{n}\right)^{2/q} \\
    \text{s.t.}\quad
    & 0\preceq Y\preceq I, \\
    & \operatorname{Tr}(Y) \le k, \\
    & x_i^\top(I-Y)x_i=\tau_i, \qquad \forall i\in[n], \\
    & Y\in\mathbb{R}^{d\times d}.
\end{aligned}
\end{equation}
Since $\left(\frac{\sum_{i=1}^{n}\tau_i^{q/2}}{n}\right)^{2/q}$ is a $\ell_{\frac{q}{2}}$-norm function that is convex for any $q\ge 2$, this is a valid convex 
relaxation, and can thus be solved in polynomial time to any desired accuracy. Let $(Y^*,\tau_i^*)$ be an optimal solution of the program, and write the
eigendecomposition of $Y^*$ as
\[
    Y^*=\sum_i \lambda_i v_i v_i^\top,
\]
where the $\lambda_i$'s are eigenvalues and the $v_i$'s are eigenvectors. Define the
space $\hat{S}$ as
\[
    \hat{S}=\operatorname{span}\left\{v_i:\lambda_i\ge \frac{1}{1+\epsilon}\right\}.
\]
Since $\sum_i\lambda_i=\operatorname{Tr}(Y^*)\le k$ and $\lambda_i\ge 0$ for all $i$, this implies that
\[
    \left|\left\{i:\lambda_i\ge \frac{1}{1+\epsilon}\right\}\right|
    \le (1+\epsilon)k.
\]
Therefore, $\dim(\hat{S})\le (1+\epsilon)k$. Now consider the matrix $I-\Pi_{\hat{S}}$. By the definition of $\hat{S}$,
\[
    I-\Pi_{\hat{S}}
    =
    \sum_{i:\lambda_i<\frac{1}{1+\epsilon}} v_i v_i^\top.
\]
For every $i$ such that $\lambda_i<1/(1+\epsilon)$, we have
\[
    \left(1+\frac{1}{\epsilon}\right)(1-\lambda_i)\ge 1.
\]
Thus,
\[
    I-\Pi_{\hat{S}}
    \preceq
    \sum_{i:\lambda_i<\frac{1}{1+\epsilon}}
    \left(1+\frac{1}{\epsilon}\right)(1-\lambda_i)v_i v_i^\top
    \preceq
    \sum_i \left(1+\frac{1}{\epsilon}\right)(1-\lambda_i)v_i v_i^\top
    =
    \left(1+\frac{1}{\epsilon}\right)(I-Y^*).
\]
This implies that for every $i\in[n]$,
\[
    x_i^\top(I-\Pi_{\hat{S}})x_i
    \le
    \left(1+\frac{1}{\epsilon}\right)x_i^\top(I-Y^*)x_i
    =
    \left(1+\frac{1}{\epsilon}\right)\tau_i^*.
\]
Applying this inequality for all $i$ in the definition of the $\ell_{(2,q)}$ norm of
$(I-\Pi_{\hat{S}})X$ gives
\begin{equation}\label{eq:sdp_rouding_approx}
\begin{aligned}
    \|(I-\Pi_{\hat{S}})X\|_{(2,q)}^2
    &=
    \left(\frac{\sum_i\left(x_i^\top(I-\Pi_{\hat{S}})x_i\right)^{q/2}}{n}\right)^{2/q} \\
    &\le
    \left(1+\frac{1}{\epsilon}\right)
    \left(\frac{\sum_i(\tau_i^*)^{q/2}}{n}\right)^{2/q}.
\end{aligned}
\end{equation}
Since $(Y^*,\tau_i^*)$ is an optimal solution for the SDP in equation \ref{eq:sdp},
choosing $Y=\Pi_{S^*}$ and $\tau_i=x_i^\top(I-\Pi_{S^*})x_i$ gives a feasible SDP
solution with objective value at least the SDP optimum. Hence
\[
    \left(\frac{\sum_i(\tau_i^*)^{q/2}}{n}\right)^{2/q}
    \le
    \left(\frac{\sum_i\left(x_i^\top(I-\Pi_{S^*})x_i\right)^{q/2}}{n}\right)^{2/q}.
\]
Combining this inequality with equation \ref{eq:sdp_rouding_approx} gives
\[
    \|(I-\Pi_{\hat{S}})X\|_{(2,q)}^2
    \le
    \left(1+\frac{1}{\epsilon}\right)
    \|(I-\Pi_{S^*})X\|_{(2,q)}^2,
\]
completing the proof.
\end{proof}

Now, we present an algorithm for the $\ell_{(2,q)}$ norm column subset selection problem as below:

\begin{algorithm}[H]
\caption{$\ell_{(2,q)}$ Column Subset Selection by SDP Rounding and Local Search}\label{alg:general_css}
\begin{algorithmic}[1]
\State \textbf{Input:} $X=[x_1,\ldots,x_n]\in\mathbb{R}^{d\times n}$, budget $r$, and accuracy parameter $\epsilon>0$.
\State Solve the SDP in \eqref{eq:sdp} with trace constraint $\operatorname{Tr}(Y) \le r$, and let $(Y^{*},\tau_i^{*})$ be an optimal solution.
\State Compute the eigendecomposition $Y^{*}=\sum_i\lambda_i u_i u_i^\top$.
\State Define $\hat{S}=\spanop\{u_i: \lambda_i\ge 1/(1+\epsilon)\}$ and, for every $i\in[n]$, set $\alpha_i=\sqrt{x_i^\top(I-\Pi_{\hat{S}})x_i}$.
\State Create the normalized matrix $\hat{X}=[\hat{x}_1,\ldots,\hat{x}_n]$, where $\hat{x}_i=x_i/\alpha_i$.
\State Run the one-swap local search procedure to find a set $J^{*}$ that maximizes
\[
    J^{*}=\argmax_{J\subseteq[n],\ |J|\le r(1+\epsilon)^2}
    \det\left(I+\sum_{i\in J}\hat{x}_i\hat{x}_i^\top\right).
\]
\State \Return the set of columns $C=\{x_i:i\in J^{*}\}$.
\end{algorithmic}
\end{algorithm}

Now, we present a formal theorem that gives the guarantee of Algorithm \ref{alg:general_css}.

\begin{theorem}\label{thm:general_lq_continuous}
Given a matrix $X=[x_1,\dots,x_n]\in\mathbb{R}^{d\times n}$, an integer
$r\le n$, and $q\ge2$, let $\Delta^*$ denote the smallest possible squared $\ell_{(2,q)}$-norm error of the residual matrix obtained by projecting $X$ onto a subspace of dimension at most $r$, namely
\[
    \Delta^*
    =
    \min_{\substack{S\subseteq\mathbb{R}^d\\ \dim(S)\le r}}
    \left\|(I_d-\Pi_S)X\right\|_{(2,q)}^2.
\]
Then, for any $\epsilon>0$, Algorithm \ref{alg:general_css} returns a set of
columns $C$ with $|C|\le r(1+\epsilon)^2$ such that
\[
    \left\|(I_d-\Pi_C)X\right\|_{(2,q)}^2
    \le
    \left(\frac{1+3\epsilon+\epsilon^2}{\epsilon^2}\right)
    \left(1+\frac{1}{\epsilon}\right)
    \Delta_{\mathrm{cont}}^*.
\]
\end{theorem}

\begin{proof}
Let $S^{*}$ be an optimal subspace attaining $\Delta^*$, so
that
\[
    S^{*}
    =
    \argmin_{S\subseteq\mathbb{R}^{d},\ \dim(S)\le r}
    \|(I-\Pi_S)X\|_{(2,q)}^2.
\]

In Step 2, Algorithm \ref{alg:general_css} solves the SDP in equation
\ref{eq:sdp} with trace constraint $\operatorname{Tr}(Y)\le r$ and obtains an
optimal solution $(Y^{*},\tau_i^{*})$. By Lemma
\ref{lem:sdp_thresholding}, the space $\hat{S}$ defined in Step 4 satisfies
$\dim(\hat{S})\le r(1+\epsilon)$ and
\begin{equation}\label{eq:l2q_sdp}
    \|(I-\Pi_{\hat{S}})X\|_{(2,q)}^2
    \le
    \left(1+\frac{1}{\epsilon}\right)
    \|(I-\Pi_{S^{*}})X\|_{(2,q)}^2.
\end{equation}
The normalization in Step 5 gives, for every $i\in[n]$,
\[
    \hat{x}_i^\top(I-\Pi_{\hat{S}})\hat{x}_i
    =
    \frac{x_i^\top(I-\Pi_{\hat{S}})x_i}{\alpha_i^2}
    \le 1.
\]
Let $\hat r=\dim(\hat S)\le r(1+\epsilon)$. Applying Lemma
\ref{lem:det-rounding} to the normalized columns
$\{\hat{x}_i\}_{i\in[n]}$ with subspace $B=\hat{S}$, rank parameter
$\hat r$, and $\Delta=1$, the local-search step returns a set $C$ with
$|C|\le(1+\epsilon)\hat r\le r(1+\epsilon)^2$ such that, for every
$i\in[n]$,
\[
    \|(I-\Pi_C)\hat{x}_i\|_2^2
    \le
    \left(\frac{1+3\epsilon+\epsilon^2}{\epsilon^2}\right).
\]
Since $\hat{x}_i=x_i/\alpha_i$, de-normalizing gives
\[
    \|(I-\Pi_C)x_i\|_2^2
    \le
    \left(\frac{1+3\epsilon+\epsilon^2}{\epsilon^2}\right)
    \alpha_i^2
    =
    \left(\frac{1+3\epsilon+\epsilon^2}{\epsilon^2}\right)
    x_i^\top(I-\Pi_{\hat{S}})x_i
    \qquad \forall i\in[n].
\]
Taking the $\ell_{q/2}$ norm over these squared residuals and using equation \ref{eq:l2q_sdp} gives
\[
    \|(I-\Pi_C)X\|_{(2,q)}^2
    \le
    \left(\frac{1+3\epsilon+\epsilon^2}{\epsilon^2}\right)
    \|(I-\Pi_{\hat{S}})X\|_{(2,q)}^2
    \le
    \left(\frac{1+3\epsilon+\epsilon^2}{\epsilon^2}\right)
    \left(1+\frac{1}{\epsilon}\right)
    \Delta^*.
\]
This completes the proof.
\end{proof}

\section{Algorithms for Kirchhoff index and Resistance diameter}

Finally, in this section, we present algorithms for edge augmentation to improve the Kirchhoff index and the resistance diameter using the column subset selection algorithms discussed in Section \ref{sec:css}.

We first present the algorithm for edge augmentation to improve the Kirchhoff index.

\begin{algorithm}[H]
\caption{Edge Augmentation for Minimizing Kirchhoff Index}\label{alg:kirchhoff-edge-augmentation}
\begin{algorithmic}[1]
\State \textbf{Input:} Connected undirected graph $G=(V,E)$, budget $k$, and accuracy parameter $\epsilon$.
\For{each vertex $r\in V$}
    \State Form the grounded Laplacian matrix $Q_r=\lap_{-r}$.
    \State Take the Cholesky decomposition of $Q_r^{-1}=B^\top B$ with $B=[b_u]_{u\in V\setminus\{r\}}$.
    \State Run the algorithm of \citet{guruswami2012optimal} for Frobenius norm column subset selection on matrix $B$, target rank $2k$, and output size $m=2k(1+\epsilon)$.
    \State Let $T_r\subseteq V\setminus\{r\}$ be the vertices corresponding to the selected $m$ columns.
    \State Add the non-existent star edges $F_{T_r}=\{(r,t):t\in T_r\}$ to obtain the augmented graph $G_r= G \cup F_{T_r}$.
    \State Compute the Kirchhoff index $\kirch_{G_r}$.
\EndFor
\State \Return graph $G_p$, where $p=\argmin_{r\in V}\kirch_{G_r}$.
\end{algorithmic}
\end{algorithm}

Now, we present a formal theorem that gives the guarantee of Algorithm \ref{alg:kirchhoff-edge-augmentation}.

\begin{theorem}\label{thm:kirchhoff-edge-augmentation}
If $F^{*}$ is an optimal set of $k$ edges whose addition to $G$ gives Kirchhoff index $\kirch_{G \cup F^{*}}$, then Algorithm \ref{alg:kirchhoff-edge-augmentation} adds at most $2k(1+\epsilon)$ edges and returns a graph with Kirchhoff index $ \le 2\left(1+\frac{1}{\epsilon}\right)\kirch_{G \cup F^{*}}+n(n-1).$
\end{theorem}

\begin{proof}
First, we write
\[
    \kirch_{G \cup F^{*}}
    =
    \sum_{u<v} R_{G \cup F^{*}}(u,v)
    =
    \frac{1}{2}\sum_{v\in V} R_{G \cup F^{*}}(v),
\]
where $R_{G \cup F^{*}}(v)=\sum_{u\in V}R_{G \cup F^{*}}(u,v)$. Since
$\sum_{v\in V}R_{G \cup F^{*}}(v)=2\kirch_{G \cup F^{*}}$, by the pigeonhole principle there exists a vertex $s\in V$ such that
\begin{equation}\label{eq:good_vertex}
    R_{G \cup F^{*}}(s)
    \le
    \frac{2\kirch_{G \cup F^{*}}}{n}.
\end{equation}
We analyze the iteration of Algorithm \ref{alg:kirchhoff-edge-augmentation} in which the for loop chooses this vertex $s$. In Steps 3 to 6, the algorithm finds a set $T_s$ of $m=2k(1+\epsilon)$ central vertices that approximates the source-constrained \CVSSUM{} objective, namely the total set-vertex effective resistance from set $T_s\cup\{s\}$.

By Lemma \ref{lem:centalvertices_link_css_summation}, finding these central vertices for a fixed source vertex $s$ is equivalent to solving a column subset selection problem with the Frobenius norm objective on the matrix $B$ formed in Steps 3 and 4. Therefore, applying Theorem \ref{thrm:guruswamy} to the algorithm of \citet{guruswami2012optimal} with target rank $2k$ and output size $m=2k(1+\epsilon)$ gives
\begin{align*}
    \sum_v R_G(T_s\cup\{s\},v)
    \le
    \left(\frac{2k\epsilon+1+2k}{2k\epsilon+1}\right)
    \left(
        \min_{P\subseteq V,\ |P|\le 2k}
        \sum_v R_G(\{s\}\cup P,v)
    \right).
\end{align*}
Combining this approximation guarantee with the second statement of
Lemma \ref{lem:summation_edge_reduction}, applied to $C=T_s$ and $E_C = F_{T_s}$, at Step 7 of Algorithm gives
\begin{equation}\label{eq:midcal}
    \begin{aligned}
    R_{G \cup F_{T_s}}(s)
    &\le \sum_v R_G(T_s\cup\{s\},v) + (n-1) \\
    &\le
    \left(\frac{2k\epsilon+1+2k}{2k\epsilon+1}\right)
    \left(
        \min_{P\subseteq V,\ |P|\le 2k}
        \sum_v R_G(\{s\}\cup P,v)
    \right)
    +(n-1).
    \end{aligned}
\end{equation}
Now, using the first statement of Lemma \ref{lem:summation_edge_reduction} with $F = F^{*}$ and $C = C_{F^{*}}$ that contains the end points of $F^{*}$ satisfies 
\begin{equation} \label{eq:int_mid_opt_sum}
\sum_v R_G(\{s\}\cup C_{F^{*}},v ) \le R_{G \cup F^{*}}(s)
\end{equation}
Since $C_{F^{*}}$ is one feasible set of atmost $2k$ vertices,
\[
    \min_{P\subseteq V,\ |P|\le 2k}
    \sum_v R_G(\{s\}\cup P,v)
    \le
    \sum_v R_G(\{s\}\cup C_{F^{*}},v ).
\]
Combining this inequality and equation \ref{eq:int_mid_opt_sum} together with equation \ref{eq:midcal},  gives
\[
    R_{G \cup F_{T_s}}(s)
    \le
    \left(\frac{2k\epsilon+1+2k}{2k\epsilon+1}\right)
    R_{G \cup F^{*}}(s)
    +(n-1).
\]
Using Lemma \ref{lem:kirchoff_single_source}, we obtain
\[
    \kirch_{G \cup F_{T_s}}
    \le
    n\cdot R_{G \cup F_{T_s}}(s)
    \le
    n\left(\frac{2k\epsilon+1+2k}{2k\epsilon+1}\right)
    R_{G \cup F^{*}}(s)
    +n(n-1).
\]
Applying equation \ref{eq:good_vertex} gives
\[
    \kirch_{G \cup F_{T_s}}
    \le
    2\left(1+\frac{2k}{2k\epsilon+1}\right)
    \kirch_{G \cup F^{*}}
    +n(n-1).
\]
Since $\frac{2k}{2k\epsilon+1}\le \frac{1}{\epsilon}$, we get
\[
    \kirch_{G \cup F_{T_s}}
    \le
    2\left(1+\frac{1}{\epsilon}\right)
    \kirch_{G \cup F^{*}}
    +n(n-1).
\]
Finally, Algorithm \ref{alg:kirchhoff-edge-augmentation} returns the graph $G_p$ with the smallest Kirchhoff index among all iterations. Therefore,
\[
    \kirch_{G_p}
    \le
    \kirch_{G \cup F_{T_s}}
    \le
    2\left(1+\frac{1}{\epsilon}\right)
    \kirch_{G \cup F^{*}}
    +n(n-1).
\]
This completes the proof.
\end{proof}

Now, we present the algorithm for edge augmentation to improve the resistance diameter.

\begin{algorithm}[H]
\caption{Graph Augmentation for Minimizing Resistance Diameter}\label{alg:resdiameter-edge-augmentation}
\begin{algorithmic}[1]
\State \textbf{Input:} Connected undirected graph $G=(V,E)$, budget $k$, and accuracy parameters $\epsilon,\delta$.
\State Pick a random vertex $s\in V$.
\State Form the grounded Laplacian matrix $Q_s=\lap_{-s}$.
\State Take the Cholesky decomposition of $Q_s^{-1}=B^\top B$ with $B=[b_u]_{u\in V\setminus\{s\}}$.
\State Run Algorithm \ref{alg:linf-css} for $\ell_{(2,\infty)}$ norm column subset selection on matrix $B$ with target rank $2k$, and output a set of columns $C$ with $|C|\le 2k(1+\epsilon)$.
\State Let $T_s\subseteq V\setminus\{s\}$ be the vertices corresponding to the selected columns in $C$.
\State Add the non-existent star edges $F_{T_s}=\{(s,t):t\in T_s\}$ to obtain the augmented graph $G_s= G \cup F_{T_s}$.
\State \Return graph $G_s$.
\end{algorithmic}
\end{algorithm}

Here, we present a formal theorem that gives the guarantee of Algorithm \ref{alg:resdiameter-edge-augmentation}.

\begin{theorem}\label{thm:resdiameter-edge-augmentation}
If $F^{*}$ is an optimal set of $k$ edges whose addition to $G$ gives resistance diameter $\diam_{G+F^{*}}$, then for any $\epsilon,\delta>0$, Algorithm \ref{alg:resdiameter-edge-augmentation} adds at most $2k(1+\epsilon)$ edges and returns a graph with resistance diameter $ \le 2\left(\frac{1+3\epsilon+\epsilon^2}{\epsilon^2}\right)(1+\delta)\diam_{G \cup F^{*}}+2.$
\end{theorem}

\begin{proof}
Let $s$ be the random vertex picked by Algorithm \ref{alg:resdiameter-edge-augmentation} in Step 2. The algorithm in Steps 3 to 6 finds a set $T_s$ with $|T_s|\le 2k(1+\epsilon)$ of central vertices that approximates the source-constrained \CVSMAX{} objective, namely the max set-vertex effective resistance from set $T_s\cup\{s\}$, with target size $2k$ and source vertex $s$.

By Lemma \ref{lem:centalvertices_link_css_diamter}, finding the central vertices with a fixed source vertex is equivalent to solving a $\ell_{(2,\infty)}$ norm column subset selection problem on the matrix $B$ defined in Steps 3 and 4. Therefore, by Theorem \ref{thrm:final_thrm_linf_continuous}, Algorithm \ref{alg:linf-css} applied to matrix $B$ with target rank $2k$ outputs a set $C$ with $|C|\le 2k(1+\epsilon)$ in Step 5, such that
\begin{align*}
    \max_v R_G(T_s\cup\{s\},v)
    \le
    \left(\frac{1+3\epsilon+\epsilon^2}{\epsilon^2}\right)(1+\delta)
    \left(
        \min_{P\subseteq V,\ |P|\le 2k}
        \max_v R_G(\{s\}\cup P,v)
    \right).
\end{align*}
Combining this approximation guarantee with the second statement of
Lemma \ref{lem:diamter_edge_reduction}, applied to $C=T_s$ and $E_C = F_{T_s}$, at Step 7 of Algorithm gives
\begin{equation}\label{eq:midcal_diam}
    \begin{aligned}
    \diam_{G \cup F_{T_s}}(s)
    &\le \max_v R_G(T_s\cup\{s\},v) +1 \\
    &\le
    \left(\frac{1+3\epsilon+\epsilon^2}{\epsilon^2}\right)(1+\delta)
    \left(
        \min_{P\subseteq V,\ |P|\le 2k}
        \max_v R_G(\{s\}\cup P,v)
    \right)
    +1.
    \end{aligned}
\end{equation}
Now, using the first statement of Lemma \ref{lem:diamter_edge_reduction} with $F = F^{*}$ and $C = C_{F^{*}}$ that contains the end points of $F^{*}$ satisfies 
\begin{equation} \label{eq:int_mid_opt_max}
\max_v R_G(\{s\}\cup C_{F^{*}},v ) \le \diam_{G \cup F^{*}}(s)
\end{equation}
Since $C_{F^{*}}$ is one feasible set of atmost $2k$ vertices,
\[
    \min_{P\subseteq V,\ |P|\le 2k}
        \max_v R_G(\{s\}\cup P,v)
    \le\max_v R_G(\{s\}\cup C_{F^{*}},v ).
\]
Combining this inequality and equation \ref{eq:int_mid_opt_max} together with equation \ref{eq:midcal_diam},  gives
\[
    \diam_{G \cup F_{T_s}}(s)
    \le
    \left(\frac{1+3\epsilon+\epsilon^2}{\epsilon^2}\right)(1+\delta)
    \diam_{G \cup F^{*}}(s)
    +1.
\]
Using Lemma \ref{lem:diameter_single_source}, we obtain
\[
    \diam_{G \cup F_{T_s}}
    \le
    2\diam_{G \cup F_{T_s}}(s)
    \le
    2\left(\frac{1+3\epsilon+\epsilon^2}{\epsilon^2}\right)(1+\delta)
    \diam_{G \cup F^{*}}(s)
    +2.
\]
Finally, since $\diam_{G \cup F^{*}}(s)\le \diam_{G \cup F^{*}}$, we get
\[
    \diam_{G \cup F_{T_s}}
    \le
    2\left(\frac{1+3\epsilon+\epsilon^2}{\epsilon^2}\right)(1+\delta)
    \diam_{G \cup F^{*}}
    +2.
\]
This completes the proof.
\end{proof}

\section{AI Disclosure}\label{sec:ai-disclosure}
We used ChatGPT 5.5 Pro and 5.6 (Sol) to assist with the development of results. As discussed in Section~\ref{sec:introduction}, the model helped find one of the key connections in the paper. The authors note that this idea existed in some form in prior works, especially in~\cite{guruswami2012optimal}. The tool materially affected Section~\ref{sec: reductions} (specifically Lemma~\ref{lem:centalvertices_link_css_diamter}) and Section~\ref{app:diameter-additive-term}. In the latter case, even though the section is an add-on to the paper, the model found both the algorithm and the analysis, which was unexpected. The authors verified the correctness and originality of all content including references.

\bibliography{ref}
\bibliographystyle{plainnat}

\appendix

\input{appendix}

\section{Appendix}

\subsection{Proof of Lemma~\ref{lem:single-block-residual}}
\label{app:single-block-residual}

\begin{proof}
By definition of orthogonal projection,
\[
    \left\|
        \left(I_d-\Pi_{\spanop\{x_{b,j}:j\in[1,\ell]\}}\right)x_{b,0}
    \right\|_2^2
    =
    \min_{c_1,\ldots,c_\ell}
    \left\|x_{b,0}-\sum_{i=1}^{\ell}c_i x_{b,i}\right\|_2^2.
\]
Using $x_{b,i}=v_{b,i}+\alpha z_b$, we obtain
\[
    x_{b,0}-\sum_{i=1}^{\ell}c_i x_{b,i}
    =
    \left(v_{b,0}-\sum_{i=1}^{\ell}c_i v_{b,i}\right)
    +
    \alpha\left(1-\sum_{i=1}^{\ell}c_i\right)z_b.
\]
The first summand lies in subspace $V_b$, whereas the second lies in subspace $Z_b$. Since
$V_b\perp Z_b$, the squared norm of their sum is the sum of their squared
norms. Hence, the objective is
\[
    \min_{c_1,\ldots,c_\ell}
    \left\|
        v_{b,0}-\sum_{i=1}^{\ell}c_i v_{b,i}
    \right\|_2^2
    +
    \alpha^2\left(1-\sum_{i=1}^{\ell}c_i\right)^2\\
\]
Using 
$v_{b,0}=-\sum_{i=1}^{\ell}v_{b,i}$, this simplifies to
\[
    \min_{c_1,\ldots,c_\ell}
    \left\|
        \sum_{i=1}^{\ell}(1+c_i)v_{b,i}
    \right\|_2^2
    +
    \alpha^2\left(1-\sum_{i=1}^{\ell}c_i\right)^2.
\]
Set $a_i=1+c_i$ for each $i\in[\ell]$. Since
$1-\sum_{i=1}^{\ell}c_i=\ell+1-\sum_{i=1}^{\ell}a_i$, the objective becomes
\begin{equation} \label{eq:convex_quad}
    F(a_1,\ldots,a_\ell)
    =
    \left\|\sum_{i=1}^{\ell}a_i v_{b,i}\right\|_2^2
    +
    \alpha^2\left(\ell+1-\sum_{i=1}^{\ell}a_i\right)^2.
\end{equation}
Using $\|v_{b,i}\|_2=1$ and
$\langle v_{b,i},v_{b,j}\rangle=-1/\ell$ for $i\neq j$ as they are from unit regular simplex, we have
\[
    \left\|\sum_{i=1}^{\ell}a_i v_{b,i}\right\|_2^2
    =
    \sum_{i=1}^{\ell}a_i^2
    -
    \frac{1}{\ell}\sum_{i\neq j}a_i a_j.
\]
Therefore,
\begin{equation} \label{eq:middle_obj}
    F(a_1,\ldots,a_\ell)
    =
    \sum_{i=1}^{\ell}a_i^2
    -
    \frac{1}{\ell}\sum_{i\neq j}a_i a_j
    +
    \alpha^2\left(\ell+1-\sum_{i=1}^{\ell}a_i\right)^2.
\end{equation}
The function $F$ is a convex quadratic from equation \ref{eq:convex_quad}. Thus, at a minimizer, for every
$j\in[\ell]$,
\[
    \frac{\partial F}{\partial a_j}
    =
    2a_j-\frac{2}{\ell}\sum_{i\neq j}a_i
    -
    2\alpha^2\left(\ell+1-\sum_{i=1}^{\ell}a_i\right).
\]
Subtracting the stationarity equations for $a_j$ and $a_{j'}$ gives
\[
    \left(1+\frac{1}{\ell}\right)(a_j-a_{j'})=0.
\]
Hence, all variables are equal at the minimizer. Writing $a_i=a$ for every
$i\in[\ell]$ in equation \ref{eq:middle_obj}, we obtain the new objective as
\[
   \min_a  \quad \ell a^2-\frac{1}{\ell}\ell(\ell-1)a^2
    +\alpha^2(\ell+1-\ell a)^2
    =
    a^2+\alpha^2(\ell+1-\ell a)^2.
\]
The derivative of this one-variable objective vanishes when
\[
    a=\frac{\alpha^2\ell(\ell+1)}{1+\alpha^2\ell^2}.
\]
For this choice of $a$, substituting in the expression yields
\begin{align*}
    \min_{a_1,\ldots,a_\ell}F(a_1,\ldots,a_\ell)
    &=
    \left(
        \frac{\alpha^2\ell(\ell+1)}
        {1+\alpha^2\ell^2}
    \right)^2
    +
    \alpha^2
    \left(
        \frac{\ell+1}
        {1+\alpha^2\ell^2}
    \right)^2\\
    &=
    \frac{\alpha^2(\ell+1)^2\bigl(1+\alpha^2\ell^2\bigr)}
    {\bigl(1+\alpha^2\ell^2\bigr)^2}
    =
    \frac{\alpha^2(\ell+1)^2}{1+\alpha^2\ell^2}.
\end{align*}
This proves the claim.
\end{proof}

\subsection{Constant factor approximation without additive factors}
\label{app:diameter-additive-term}
In this section, we prove that the additive factor in our main result on augmentation for the resistance diameter objective (Theorem \ref{thm:resdiameter-edge-augmentation}) can be removed. We do this by giving a different algorithm for the case where the optimum objective value is < 1.

\paragraph{Outline.} Suppose we are able to guess the optimum objective value $\delta$. The algorithm is very simple (illustrated for now with $\epsilon = 1$): we find a maximal set of vertices $A$ that have a pairwise distance $> 2\delta$ in the graph. This is done in the natural greedy way by choosing a vertex at a distance $> 2\delta$ from the existing vertices (if one exists). Note that if $|A|=1$, we are already done, there is no need to add edges. The key claim is that for the right guess of $\delta$, the number of such vertices that one can find in $G$ (the given graph) is at most $1 + O(k\delta)$. Once we have this, it is easy to see that by adding roughly $O(\tfrac{1}{\delta}) |A| = O(k)$ edges between these vertices, we can make the effective resistance distance between them to be $O(\delta)$,\footnote{This is using the fact that a random degree-$d$ graph on a graph has pairwise effective resistance $\approx 1/d$.} which then implies that the diameter in the resulting graph is also $O(\delta)$. 

Thus the key to the argument is the bound on $|A|$. This is done via an interesting and indirect argument. (As stated in the AI Use Statement, the argument was discovered by ChatGPT 5.6 (Sol), verified and written below by the authors.) The idea is to use the concept of ``Kron reduction'', which given a set of terminals $A$ in a graph $G$, produces a new weighted graph (weight of an edge is its conductance) whose vertex set is $A$, and which maintains the electrical properties in $G$, as long as we restrict to the terminals. In particular, pairwise effective resistances are maintained. Now observe that the weights $w_{ij}$ satisfy $\sum_{i,j \in A} w_{ij} R_G(i,j) = (q-1)$. (This is a well-known fact about Laplacians.) Because $R_G(i,j) > 2\delta$ by definition, we obtain an upper bound on $\sum_{i,j} w_{ij}$ on the initial graph. Likewise, one sees that if one computes the weights in the \emph{augmented graph} $w_{ij}'$, we must have $\sum_{ij} w_{ij}' R_{G \cup F^*}(i,j) = (q-1)$. But in this case, all the resistance distances are $< \delta$, and so we obtain a lower bound on $\sum_{i,j} w_{ij}'$. However, they argue that if two graphs differ only by a small number of edges, the weights in the Kron reduced graph cannot vary too much! This yields an upper on $|A|$ as desired.

\begin{algorithm}[H]
\caption{Low-diameter augmentation by greedy resistance clustering}
\label{alg:no-additive}
\begin{algorithmic}[1]
\State \textbf{Input:} Connected unweighted graph $G=(V,E)$, budget $k$, and accuracy parameters $\epsilon,\eta>0$.
\State Compute the effective resistance $R_G(u,v)$ for every pair
       $u,v\in V$.
\State Set $\delta_{\min}\gets 2/n$, $\delta_{\max}\gets 1$,
       $\delta^*\gets\delta_{\max}$, and $C^*\gets\emptyset$.
\While{$\delta_{max}>(1+\eta)\delta_{min}$}
    \State $\delta\gets(\delta_{\min}+\delta_{\max})/2$.
    \State Pick a arbitrary vertex $c_1$ and set $C_\delta\gets\{c_1\}$.
    \While{$\displaystyle
        \max_{v\in V}\min_{c\in C_\delta}R_G(v,c)>(1+\frac{1}{\eps})\delta$}
        \State Find 
        $\displaystyle v^* = \argmax_{v\in V}
           \min_{c\in C_\delta}R_G(v,c)$.
        \State $C_\delta\gets C_\delta\cup\{v^*\}$.
    \EndWhile
    \If{$|C_\delta|\le 1+k\delta(1+\eps)$}
        \State $\delta^*\gets\delta$ and $C^*\gets C_\delta$.
        \State $\delta_{\max}\gets\delta$.
    \Else
        \State $\delta_{\min}\gets\delta$.
    \EndIf
\EndWhile
\State Set $h\gets\left\lceil 1/\delta^*\right\rceil$.
\State Choose a set $H\subseteq V$ of $h$ hub vertices.
\State Add every missing edge between a hub in $H$ and a cluster center in
       $C^*$:
       \[
           F:=\bigl\{\{z,c\}:z\in H,\ c\in C^*,\ z\ne c\bigr\}\setminus E.
       \]
\State \Return graph $G \cup F$.
\end{algorithmic}
\end{algorithm}

To analyze the algorithm, we first discuss about the concept of Kron reduction in a graph \cite{dorfler2012kron}.

\paragraph{\underline{Kron Reduction:}}
For any connected weighted graph $G=(V,E,w)$, where $w_{ij}$ is the conductance assigned to edge $(i,j)$ (that is, $w_{ij}=1/r_{ij}$, with $r_{ij}$ denoting the resistance of edge $(i,j)$), let
$A\subseteq V$ be a set of terminal vertices and
$B=V\setminus A$ be the set of interior vertices. The Kron reduction of $G$ onto the terminal set $A$ produces a new graph $G_A = (A, E^A,w^{A})$ by eliminating the interior vertices in $B$ and replacing their influence with appropriate edge weights between vertices in $A$. This preserves the electrical behavior observed at the terminals. More formally, the energy characterization defines the Kron-reduced graph as a graph whose energy, for every prescribed vector of terminal potentials $z\in \mathbb R^{|A|}$ on $A$, is the same as the energy of the original graph $G$ under those terminal potentials. We derive the exact expression for $G_A$ below.

Let $x \in \mathbb{R}^{|V|}$ be the vector of potentials at the vertices. By Ohm's law, the energy of the electrical network $G$ is
\[
\mathcal{E}(G) = \sum_{(i,j) \in E} w_{ij}(x_i - x_j)^2 = x^{\top} \lap_{G} x,
\]
where $\lap_{G}$ is the Laplacian of the weighted graph $G$, whose edge weights are conductances. In Kron reduction, the voltages at the terminal set $A$ are fixed. By the principle of least energy, the voltages at the nonterminal vertices in $B$ are chosen to minimize the total energy of the network. Thus, the minimum energy for the fixed terminal voltages $z$ is given by:
\begin{equation} \label{eq:kron_opt}
    \mathcal{E}(G)= \min_{\substack{x\in\mathbb R^{|V|}\\x_A=z}}
        x^{\mathsf T}\lap_G x.
\end{equation}
where $x_{A}$ is the vector of voltages assigned to the vertices in $A$. By the energy characterization of Kron reduction, it follows that
\[
z^{\mathsf T}\lap_{G_A} z= \min_{\substack{x\in\mathbb R^{|V|}\\x_A=z}}
        x^{\mathsf T}\lap_G x.
\]
Let $x^{*}$ be the unique extension of $z$ that gives the optimal voltages. Setting the first-order optimality conditions to zero (that is, equating the partial derivatives to zero) implies that $x^*$ is harmonic on $B$: the value at each nonterminal vertex is the average of the values at its neighbors (equivalently, by Kirchhoff's law, the total current at each nonterminal vertex in $B$ is zero). These optimality equations can be written using the block matrix of $\lap_{G}$ as follows:
\begin{equation} \label{eq:current_opt_cond}
  (\lap_{BA})z + (\lap_{BB})x^{*}_B = 0, \quad  \text{where }  \lap_G=
    \begin{bmatrix}
        \lap_{AA} & \lap_{AB}\\
        \lap_{BA} & \lap_{BB}
    \end{bmatrix}.
\end{equation}
This, in turn, implies
\begin{equation} \label{eq: opt_voltage_int}
    x_B^*=-\lap_{BB}^{-1} \lap_{BA}z.
\end{equation}
Substituting this into equation~\ref{eq:kron_opt} gives
\begin{align*}
z^{\mathsf T}\lap_{G_A} z &= (x_{A}^{*})^{\mathsf T}\lap_{AA} (x_{A}^{*}) + (x_{A}^{*})^{\mathsf T}\lap_{AB} (x_{B}^{*}) + (x_{B}^{*})^{\mathsf T}\lap_{BA} (x_{A}^{*}) + (x_{B}^{*})^{\mathsf T}\lap_{BB} (x_{B}^{*}) \\
&= (z)^{\mathsf T}\lap_{AA} (z) + (z)^{\mathsf T}\lap_{AB} (-L_{BB}^{-1}L_{BA}z) + (x_{B}^{*})^{\mathsf T} \left( (\lap_{BA})z + (\lap_{BB}) x_{B}^{*} \right) \\
\end{align*}
Since $(\lap_{BA})z + (\lap_{BB})x^{*}_B = 0$ from equation \ref{eq:current_opt_cond}, this expression simplifies to
\[
 z^{\mathsf T}\lap_{G_A} z = z^{\mathsf T}(\lap_{AA} - \lap_{AB}\lap_{BB}^{-1} \lap_{BA}) z
\]
Hence, the Laplacian of the Kron-reduced matrix $\lap_{G_{A}}$ is given by the Schur complement of the block $\lap_{AA}$ in the Laplacian matrix, as follows:
\[
\lap_{G_A} = \lap_{AA} - \lap_{AB}\lap_{BB}^{-1} \lap_{BA}.
\]
To show that $\lap_{AA} - \lap_{AB}\lap_{BB}^{-1} \lap_{BA}$ is a valid graph Laplacian, we need to show that all its rows sum to zero (i.e., $\lap_{G_A}\cdot 1_A = 0$) and that all its off-diagonal entries are nonpositive. To establish the first property, we use the fact that $\lap_G$ is orthogonal to the all-ones vector, which implies
\[
    \lap_{BA}\mathbf1_A+\lap_{BB}\mathbf1_B=0 \quad \lap_{AA}\mathbf1_A+\lap_{AB}\mathbf1_B=0
\]
This, in turn, implies $ \lap_{BB}^{-1} \lap_{BA} 1_A = -1_B$. Substituting this into the expression below gives:
\[
\lap_{G_A}\cdot 1_A = \lap_{AA} 1_A - \lap_{AB}\lap_{BB}^{-1} \lap_{BA} 1_A = \lap_{AA} 1_A + \lap_{AB} 1_B =0
\]
To establish the second property, observe that all off-diagonal entries of $\lap_{AA}$ are nonpositive and that the matrix $-\lap_{AB}\lap_{BB}^{-1} \lap_{BA}$ is entrywise negative. This follows because both $\lap_{AB}$ and $\lap_{BA}$ are entrywise nonpositive, while $\lap_{BB}^{-1}$ is entrywise nonnegative: $\lap_{BB}$ is an $M$-matrix, being a principal submatrix of the Laplacian, which is also an $M$-matrix~\cite{shan2018improving,plemmons1977m}. This completes the proof.\\

\noindent\textbf{ \underline{Properties of Kron reduction:}}
\begin{enumerate}
    \item Kron reduction preserves pairwise effective resistances between
          terminals:
          \begin{equation}
              R_{G_A}(i,j)=R_G(i,j)
              \qquad\text{for all }i,j\in A.
          \end{equation}
    With the voltage fixed at $+1$ at $i$ and at $0$ at $j$, minimizing the network energy over the potentials at all other vertices gives the effective conductance between $i$ and $j$; the effective resistance is its reciprocal. Since Kron reduction preserves this minimum energy for each prescribed set of terminal potentials, it preserves the effective conductance, and hence the effective resistance, between terminal vertices.
    \item If $q = |A|$, then the reduced conductances satisfy Foster's identity:
          \begin{equation}
              \sum_{\{i,j\}\subseteq A}
                  w_{ij}^{A}R_{G_A}(i,j)
              =q-1.
              \label{eq:terminal-foster}
          \end{equation}
    This is a standard property of the Laplacian in weighted graphs and can be proved using cyclic trace equalities~\citep{doyle1984random}.
\end{enumerate}

We now define the total-conductance potential, which is used in our analysis, and show in the following lemma how it changes when edges are added to a Kron-reduced graph.\\

\underline{\textbf{Total conductance potential ($\phi$):}} For any weighted graph $G = (V,E,w)$, define its total-conductance potential as follows:
\begin{equation}
    \phi(G)
    :=
    \sum_{\{i,j\}\subseteq A}w_{ij}
    =
    \frac{1}{2}\operatorname{Tr}(\lap_{G}).
    \label{eq:potential_function_def}
\end{equation}

We next state a lemma showing how the potential function $\phi$ changes in the Kron-reduced graph after an edge is added.

\begin{lemma}
\label{lem:terminal-conductance-accounting}
Let $G=(V,E,w)$ be a connected weighted graph, and let
$A\subset V$ be the set of terminal vertices with $q=|A|$. Let $G_A$ be the Kron reduction of $G$ onto
$A$. If a unit-conductance edge $e$ is added to $G$, then the Kron reduction of the resulting graph onto $A$, denoted by $(G\cup\{e\})_A$, satisfies
          \begin{equation}
              \phi\bigl((G\cup\{e\})_A\bigr)
              \le
              \phi(G_A)+1.
              \label{eq:unit_improvement}
          \end{equation}
\end{lemma}

\begin{proof}
To prove the lemma, we use the energy characterization of Kron reduction for the graphs $G$ and $G \cup \{e\}$.

For every prescribed vector of terminal potentials $z\in\mathbb R^{|A|}$ assigned to the vertices in $A$, the energy-minimization characterization of Kron reduction is
\begin{equation}
    z^{\mathsf T}\lap_{G_A}z
    =
    \min_{\substack{x\in\mathbb R^{|V|}\\x_A=z}}
        x^{\mathsf T}\lap_Gx.
    \label{eq:kron-energy-characterization}
\end{equation}
Let $x^{*} \in \mathbb{R}^{|V|}$ be the unique extension of $z$ that gives the optimal voltages. Then, by equation~\ref{eq: opt_voltage_int},
\[
x_B^*=-(\lap_{BB}^{-1}\lap_{BA})z.
\]

Since $\lap_{BB}$ is an $M$-matrix, its inverse $\lap_{BB}^{-1}$ is entrywise nonnegative~\cite{plemmons1977m}. Together with the fact that $\lap_{BA}$ has only nonpositive entries, this implies that the matrix $P = -(\lap_{BB}^{-1}\lap_{BA})$ is entrywise nonnegative. Combining this with the identity $\lap_{BA}\mathbf1_A+\lap_{BB}\mathbf1_B=0$ further implies
$P\mathbf1_A=\mathbf1_B$. Thus, for every $t\in V$, there is a probability
vector $p_t\in\mathbb R^{|A|}$ such that
\begin{equation}
    x_t^*=p_t^{\mathsf T}z,
    \qquad
    p_t\ge0,
    \qquad
    \mathbf1^{\mathsf T}p_t=1.
    \label{eq:pobability_rows}
\end{equation}
For a terminal $t\in A$, we take $p_t=e_t$. Applying the energy characterization of Kron reduction onto $A$ after adding $e$ gives
\[
    z^{\mathsf T}L_{(G\cup\{e\})_A}z
    =
    \min_{\substack{y\in\mathbb R^{|V|}\\y_A=z}}
    \left(y^{\mathsf T}L_Gy+(y_u-y_v)^2\right).
\]
The minimizer $x^*$ from equation~\ref{eq:kron-energy-characterization} is a feasible choice for $y$. Therefore,
\begin{align*}
    z^{\mathsf T}L_{(G\cup\{e\})_A}z
    &\le
    (x^*)^{\mathsf T}L_Gx^*+(x_u^*-x_v^*)^2.
\end{align*}
Applying equation~\ref{eq:pobability_rows} then gives
\begin{align*}
    z^{\mathsf T}L_{(G\cup\{e\})_A}z \le 
    z^{\mathsf T}L_{G_A}z
    +\bigl((p_u-p_v)^{\mathsf T}z\bigr)^2 \le z^{\mathsf T}L_{G_A}z + z^{\mathsf T} (p_u-p_v)(p_u-p_v)^{\mathsf T} z
\end{align*}
Since this inequality holds for every $z$, it follows that
\[
    L_{(G\cup\{e\})_A}-L_{G_A}
    \preceq
    (p_u-p_v)(p_u-p_v)^{\mathsf T}.
\]
Taking traces and using \eqref{eq:potential_function_def}, we obtain
\begin{align*}
    \phi\bigl((G\cup\{e\})_A\bigr)-\phi(G_A)
    &=
    \frac{1}{2}\operatorname{Tr}\!\left(
        L_{(G\cup\{e\})_A}-L_{G_A}
    \right)\\
    &\le
    \frac{1}{2}\|p_u-p_v\|_2^2\\
    &=
    \frac{1}{2}\left(
        \|p_u\|_2^2+\|p_v\|_2^2-2\langle p_u,p_v\rangle
    \right)
    \le1.
\end{align*}
The last inequality follows because $p_u$ and $p_v$ are nonnegative probability vectors whose entries sum to $1$. In particular, each has Euclidean norm at most one, and $\langle p_u,p_v\rangle\ge0$. This proves \eqref{eq:unit_improvement} and completes the proof of the lemma.
\end{proof}

Using the properties of Kron reduction noted above, we now prove a clustering lemma for the resistance-diameter edge-augmentation problem when the optimal value after adding at most $k$ edges is $\le 1$.

\begin{lemma}\label{lem:appendix-resistance-packing}
For a graph $G = (V ,E,w)$, let $\Delta^{*}$ denote the resistance diameter attained by adding an optimal set $F$ of at most $k$ non-edges. If $\Delta^{*} \le 1$, then there is no set of vertices $C$ with $|C| \ge k \Delta^{*} (1+ \epsilon) +1$ such that every pair of vertices in $C$ has effective resistance at least $\Delta^{*} (1+ \frac{1}{\epsilon})$ in $G$.\\

\end{lemma}
\begin{proof}
Let $C$ be a set of $q$ vertices such that every pair of distinct vertices
in $C$ has effective resistance at least
$ \Delta^*(1+1/\epsilon)$ in $G$. Let
$G_C=(C,E^C,w^C)$ be the Kron reduction of $G$ onto the terminal set $C$.
Since Kron reduction preserves effective resistances between terminals,
\begin{equation}
    R_{G_C}(u,v)=R_G(u,v) \ge
    \left(1+\frac{1}{\epsilon}\right)\Delta^*
    \qquad
    \text{for all distinct }u,v\in C.
    \label{eq:appendix-separated-kron-resistance}
\end{equation}
Using Foster's identity \eqref{eq:terminal-foster} together with
\eqref{eq:appendix-separated-kron-resistance}, we obtain
\begin{align}
    q-1
    &=
    \sum_{\{u,v\}\subseteq C}
        w^C_{uv}R_{G_C}(u,v) \notag\\
    &\ge
    \left(1+\frac{1}{\epsilon}\right)\Delta^*
    \sum_{\{u,v\}\subseteq C}w^C_{uv}.
    \label{eq:appendix-original-foster-bound}
\end{align}
By the definition of the total-conductance potential from~\eqref{eq:potential_function_def}, it follows that
\begin{equation}
    \phi(G_C)
    <
    \frac{q-1}{\Delta^*}\,
    \frac{\epsilon}{1+\epsilon}.
    \label{eq:appendix-original-potential-bound}
\end{equation}

Next, consider the augmented graph $G\cup F^*$ and its Kron reduction
onto $C$, denoted by $(G\cup F^*)_C=(C,E_F^C,\mu^C)$. Since the resistance diameter of
$G\cup F^*$ is $\Delta^*$, resistance preservation gives
\[
    R_{(G\cup F^*)_C}(u,v)\leq\Delta^*
    \qquad
    \text{for all distinct }u,v\in C.
\]
Applying Foster's identity once more gives
\begin{align}
    q-1
    &=
    \sum_{\{u,v\}\subseteq C}
        \mu^C_{uv}R_{(G\cup F^*)_C}(u,v) \notag\\
    &\leq
    \Delta^*
    \sum_{\{u,v\}\subseteq C}\mu^C_{uv}.
    \label{eq:appendix-augmented-foster-bound}
\end{align}
Therefore,
\begin{equation}
    \phi\bigl((G\cup F^*)_C\bigr)
    \geq
    \frac{q-1}{\Delta^*}.
    \label{eq:appendix-augmented-potential-bound}
\end{equation}
Subtracting \eqref{eq:appendix-original-potential-bound} from
\eqref{eq:appendix-augmented-potential-bound} yields
\begin{equation}
    \phi\bigl((G\cup F^*)_C\bigr)-\phi(G_C)
    >
    \frac{q-1}{(1+\epsilon)\Delta^*}.
    \label{eq:appendix-potential-gap}
\end{equation}
On the other hand, applying
Lemma~\ref{lem:terminal-conductance-accounting} recursively, once for each of the at most
$k$ edges in $F^*$, gives
\begin{equation}
    \phi\bigl((G\cup F^*)_C\bigr)-\phi(G_C)
    \leq k.
    \label{eq:appendix-potential-increase}
\end{equation}
Combining \eqref{eq:appendix-potential-gap} and
\eqref{eq:appendix-potential-increase} yields
\[
    q-1<(1+\epsilon)k\Delta^*,
\]
or equivalently,
\[
    q<(1+\epsilon)k\Delta^*+1.
\]
Thus, no set of size at least $(1+\epsilon)k\Delta^*+1$ can satisfy the stated separation condition.
\end{proof}

We now use this lemma to prove the guarantees of Algorithm~\ref{alg:no-additive}.

\begin{theorem} \label{thm:appendix-low-diameter-augmentation}
    If $F^{*}$ is an optimal set of $k$ edges whose addition to $G$ yields resistance diameter $\diam_{G+F^{*}} = \Delta^{*} < 1$, then, for any $\epsilon,\eta>0$, Algorithm~\ref{alg:no-additive} adds at most $4k(1+\epsilon)$ edges and returns a graph with resistance diameter $ \le 2\left(2+ \frac{1}{\epsilon}\right)(1+\eta)\diam_{G \cup F^{*}}.$
\end{theorem}

\begin{proof}
The while loop in Step~4 performs a binary search over possible values of
the optimal resistance diameter. In particular, it considers a value
$\delta$ satisfying
\begin{equation}
    \Delta^*\leq\delta\leq(1+\eta)\Delta^*.
\end{equation}
Steps~6--10 construct the set $C_\delta$ by the greedy procedure for this
value. Every pair of distinct centers in $C_\delta$ has effective resistance
greater than
\[
    \left(1+\frac{1}{\epsilon}\right)\delta
    \geq
    \left(1+\frac{1}{\epsilon}\right)\Delta^*.
\]
Applying
Lemma~\ref{lem:appendix-resistance-packing} gives
\[
    |C_\delta|-1
    <
    (1+\epsilon)k\Delta^*
    \leq
    (1+\epsilon)k\delta.
\]
Therefore, $C_\delta$ satisfies the acceptance condition in Step~11.
Steps~12 and~13 then store $C_\delta$ and update the current best accepted value.
Since subsequent accepted guesses can only decrease this value, the final
value $\delta^*$ satisfies
\begin{equation}
    \delta^*\leq\delta\leq(1+\eta)\Delta^*.
    \label{eq:appendix-near-optimal-guess}
\end{equation}

We next bound the number of edges added by the algorithm. Let
$q=|C^*|$. Since $C^*$ corresponds to an accepted guess, the acceptance
condition in Step~11 gives
\[
    q\leq1+(1+\epsilon)k\delta^*.
\]
Steps~18--20 choose $h=\lceil1/\delta^*\rceil$ hub vertices and add only
the missing edges between $H$ and $C^*$. Therefore,
\begin{align*}
    |F| \leq hq \leq2h(q-1)\leq2(1+\epsilon)k h\delta^*.
\end{align*}
Since $\delta^*\leq1$,
\[
    h\delta^*
    =
    \left\lceil\frac{1}{\delta^*}\right\rceil\delta^*
    \leq1+\delta^*
    \leq2.
\]
Combining these inequalities gives
\[
    |F|
    \leq
    4(1+\epsilon)k.
\]
The added edges are distinct nonedges because, in Step~21, $F$ is defined as
a set after removing all edges already present in $G$.

It remains to bound the resistance diameter. By the termination condition of
the greedy procedure in Steps~7--10, every vertex $v\in V$ has a center
$c(v)\in C^*$ such that
\begin{equation}
    R_G(v,c(v))
    \leq
    \left(1+\frac{1}{\epsilon}\right)\delta^*.
    \label{eq:appendix-greedy-cover}
\end{equation}
We next bound the resistance between any two centers $c,c'\in C^*$. If
$c=c'$, their effective resistance is zero. Otherwise, the hub construction
in Steps~18--20 provides $h$ parallel routes between $c$ and $c'$. A route
through a hub distinct from both centers consists of two unit-resistance
edges and therefore has resistance two. If one or both centers belong to
$H$, the corresponding routes are replaced by the direct unit-resistance
edge between $c$ and $c'$, which can only decrease the equivalent resistance.
Hence, the equivalent resistance of the hub subnetwork is at most that of
$h$ resistance-two paths in parallel, namely $2/h$. By Rayleigh's
monotonicity principle,
\[
    R_{G\cup F}(c,c')\leq\frac{2}{h}.
\]
Since $h=\lceil1/\delta^*\rceil\geq1/\delta^*$, in all cases we obtain
\begin{equation}
    R_{G\cup F}(c,c')\leq2\delta^*.
    \label{eq:appendix-center-resistance}
\end{equation}

For arbitrary vertices $u,v\in V$, the triangle inequality for effective
resistance, together with Rayleigh monotonicity and the bounds in
\eqref{eq:appendix-greedy-cover} and \eqref{eq:appendix-center-resistance}, gives
\begin{align*}
    R_{G\cup F}(u,v)
    &\leq
    R_{G\cup F}(u,c(u))
    +R_{G\cup F}(c(u),c(v))
    +R_{G\cup F}(c(v),v)\\
    &\leq
    \left(1+\frac{1}{\epsilon}\right)\delta^*
    +2\delta^*
    +
    \left(1+\frac{1}{\epsilon}\right)\delta^*\\
    &=
    2\left(2+\frac{1}{\epsilon}\right)\delta^*.
\end{align*}
Using \eqref{eq:appendix-near-optimal-guess}, we conclude that
\[
    \diam_{G\cup F}
    \leq
    2\left(2+\frac{1}{\epsilon}\right)
    (1+\eta)\Delta^*.
\]
This completes the proof.

Regarding the running time, Step~2 computes all pairwise effective resistances
in polynomial time. The greedy construction in Steps~6--10 and each iteration
of the binary search in Step~4 also take polynomial time. Since the search
terminates after a polynomial number of iterations, the entire algorithm runs
in polynomial time.
\end{proof}

Finally, combining Algorithm~\ref{alg:resdiameter-edge-augmentation}, analyzed
in Theorem~\ref{thm:resdiameter-edge-augmentation}, with
Algorithm~\ref{alg:no-additive}, analyzed in
Theorem~\ref{thm:appendix-low-diameter-augmentation}, gives a constant-factor
approximation for every value of the optimum. Indeed, when
$\diam_{G\cup F^*}\geq1$, the additive term $2$ in the guarantee for
Algorithm~\ref{alg:resdiameter-edge-augmentation} is at most
$2\diam_{G\cup F^*}$ and can therefore be absorbed into the approximation
factor. When $\diam_{G\cup F^*}<1$, Algorithm~\ref{alg:no-additive} gives a
constant-factor approximation without an additive term. Thus, running both
algorithms and returning the graph with the smaller resistance diameter gives
a constant-factor approximation in all cases.

\end{document}

%% file: math_commands.tex
\usepackage{amsmath,amsfonts,bm,amsthm}

\def\eqref#1{equation~\ref{#1}}

\def\1{\bm{1}}

\def\eps{{\epsilon}}

\DeclareMathAlphabet{\mathsfit}{\encodingdefault}{\sfdefault}{m}{sl}
\SetMathAlphabet{\mathsfit}{bold}{\encodingdefault}{\sfdefault}{bx}{n}

\newcommand{\R}{\mathbb{R}}

\DeclareMathOperator*{\argmax}{arg\,max}
\DeclareMathOperator*{\argmin}{arg\,min}

\DeclareMathOperator{\Tr}{Tr}

%% file: introduction.tex
Network design is a central topic in combinatorial optimization and
algorithm design~\citep{gupta2011approximation,goemans1995improved,jain2001factor,cheriyan2006network,lau2007survivable,chan2022network}. A well-studied theme is the following: given a graph
representing some network or system, how should one augment it---by
adding edges or by increasing edge capacities---so as to improve some
measure of its ``connectivity''? Such questions arise across a wide
range of applications, from infrastructure and transportation planning
to the design of robust communication and social networks.  Depending
on the application, different notions of connectivity are appropriate,
and the algorithmic complexity of the resulting optimization problems
varies widely.

In this paper, we study graph augmentation problems in which
connectivity is measured via \emph{effective resistances} between pairs of nodes.  Given a
connected, undirected graph $G = (V, E)$ with unit edge resistances,
the effective resistance $R_G(u,v)$ between two vertices $u$ and $v$
is the voltage difference induced when one unit of current is injected
at $u$ and extracted at $v$~\cite{doyle1984random}.  Effective
resistance is a classical quantity in electrical network theory, and
has found wide use as a measure of graph connectivity in theoretical computer science.  One of its most
appealing properties is that it captures not merely the existence of
paths between vertices, but the ``richness'' of those
paths: $R_G(u,v)$ decreases as more or shorter paths become
available, and is monotone under edge additions. Effective resistances are closely related to commute times in random walk theory~\cite{doyle1984random}; they also occur naturally in sampling~\cite{madry2014fast} and sparsification~\cite{spielman2008graph}. 
%

Two graph metrics that aggregate pairwise effective resistances
have received particular attention.  The first is the so-called \emph{Kirchhoff index}
$\kirch_G$, defined as the sum of effective resistances over all
unordered pairs: $\kirch_G = \sum_{u < v} R_G(u,v)$. \citep{ghosh2008minimizing} introduced the augmentation problem: add at most $k$ edges to a graph so as to minimize its $K_G$ of the resulting graph. They observe that   
\[ \kirch_G = \sum_{u<v} R_G(u,v) = \sum_{u<v} (e_u - e_v)^T \lap_G^{\dagger} (e_u - e_v) = n \cdot \operatorname{Tr}\!\bigl[\lap_G^\dagger\bigr].\]
Thus, edge augmentation ---which is equivalent to selecting $k$ edges from the set of edges currently absent in the graph--- can be viewed as an instance of $A$-optimal experimental design, a classic problem in statistics! \citep{ghosh2008minimizing} gave a heuristic rounding procedure for the semidefinite programming (SDP) relaxation of experiment design. The augmentation problem was shown to be NP-hard by \citep{kooij2023minimizing}. Recent works have analyzed the SDP for $A$-optimal experimental design thoroughly~\citep{nikolov2022proportional,madan2019combinatorial,lau2025experimental,allen2021near} but they primarily apply to the case $k>n$. When $k<n$ (which is typically the case in graph augmentation) the SDP of~\citep{ghosh2008minimizing} was shown to have an integrality gap of $\Omega \left(\sqrt{ \frac{n}{k}} \right)$ in the recent work of~\citep{yalamanchiliclustering}.  The paper also provided bi-criteria approximation guarantees, and surveys related heuristics. 

The second metric we study is the \emph{resistance diameter}
$\Gamma_G = \max_{u,v \in V} R_G(u,v)$, which captures the
\emph{worst-case} electrical separation in the graph.  While the
Kirchhoff index measures average connectivity, the resistance diameter is a more worst-case measure, relevant in settings where one must guarantee quality of
service for all pairs.  Prior work by \citet{lu2025fast} has
developed algorithms for resistance diameter augmentation; however, to the best of our knowledge, their contributions are heuristic and do not yield approximation guarantees. The resistance diameter was also studied in other contexts; e.g., 
\citet{alev2017graph} showed that graphs can be efficiently
partitioned into components of low resistance diameter, with
implications for spectral algorithms and Laplacian system
solvers.

In this paper we develop significantly improved approximation
algorithms for both the Kirchhoff-index and resistance-diameter
augmentation problems.  The key to our results is a sequence of reductions that let us go from graph augmentation to the well-studied \emph{column subset
selection problem} (CSS).  Recall that CSS asks, given a matrix $X
\in \mathbb{R}^{d \times n}$ and an integer budget $k$, to select $k$
columns of $X$ whose span provides the best approximation to all
columns of $X$, on aggregate~\cite{guruswami2012optimal, boutsidis2014near,
deshpande2006adaptive, frieze2004fast}.  CSS has been studied extensively in numerical linear algebra and theoretical computer science; for optimizing the Kirchoff index, we can directly use the known results on CSS, while for optimizing the resistance diameter, we need a ``column-wise error'' variant of CSS. Informally, the goal is to ensure that the span of the chosen columns well-approximates \emph{every other} column of $X$.

We study these variants of CSS and provide new algorithms with bi-criteria guarantees, as we discuss below. These variants were studied from a geometric motivation in the works of~\citep{varadarajan2007approximating, deshpande2010efficient}. Even compared to these older works, our algorithms are really simple, based on constructing an appropriate potential and performing local search. Our analysis is more involved, relying on recent techniques for studying local-search algorithms for experiment design and related problems (e.g.,~\cite{madan2019combinatorial}).

\paragraph{Statement on AI Use.}  The paper has multiple lemmas that were obtained using ChatGPT 5.5 Pro (and subsequently ChatGPT 5.6 (Sol)). Most significantly, the connection to column selection in Lemma 3.5 was found by the AI model, as was the theorem on removing the additive factor for resistance diameter (Appendix~\ref{app:diameter-additive-term}). Other uses were mostly author-guided. All statements were verified and simplified by the authors; they assume full responsibility for the writing.

%% file: appendix.tex
\section{Proofs from Section~\ref{sec: reductions}}\label{app:reductions}

\subsection{Proofs of Lemmas~\ref{lem:kirchoff_single_source} and~\ref{lem:diameter_single_source}}\label{app:reductions-1}

\begin{proof}[Proof of Lemma~\ref{lem:kirchoff_single_source}]
For any two vertices $u,v\in V$, since effective resistance is a metric, the triangle inequality implies
\begin{equation*}
    R_{G}(u,v)\le R_{G}(u,s)+R_{G}(s,v).
\end{equation*}
Summing this inequality over all unordered pairs yields
\begin{align*}
    \kirch_{G}
    &= \sum_{u<v} R_{G}(u,v) \\
    &\le \sum_{u<v}\bigl(R_{G}(u,s)+R_{G}(s,v)\bigr).
\end{align*}
Each term $R_{G}(s,x)$ appears in at most $n$ summands on the right-hand side. Hence,
\begin{equation*}
    \kirch_{G}
    \le n\sum_{x\in V}R_{G}(s,x)
    = n \cdot R_{G}(s).
\end{equation*}
This proves the lemma.
\end{proof}

\begin{proof}[Proof of Lemma~\ref{lem:diameter_single_source}]
Let $u,v\in V$ be a pair of vertices attaining the resistance diameter, i.e.,
\begin{equation*}
    \diam_G = R_G(u,v).
\end{equation*}
Since effective resistance defines a metric on $V$, it satisfies the triangle inequality. Therefore,
\begin{equation*}
    \diam_G  = R_{G}(u,v)\le R_{G}(u,s)+R_{G}(s,v).
\end{equation*}
By the definition of the resistance radius, $R_{G}(u,s) \le \diam_G(s)$ and $R_{G}(s,v) \le \diam_G(s)$. Hence,
\begin{equation*}
    \diam_G \le R_{G}(u,s)+R_{G}(s,v) \le 2 \cdot \diam_G(s).
\end{equation*}
This completes the proof.
\end{proof}

\subsection{Proof of Lemma~\ref{lem:diamter_edge_reduction}}\label{app:edge-reduction}

\begin{proof}
    For the first direction, applying the same short-circuiting and
    Rayleigh-monotonicity argument used in the first part of the proof of
    Lemma~\ref{lem:summation_edge_reduction} gives
    \[
        R_G(\{s\}\cup C,v)
        \le
        R_{G\cup F}(s,v).
    \]
    Taking the maximum over all $v\in V$ yields
    \[
        \max_{v\in V}R_G(\{s\}\cup C,v)
        \le
        \max_{v\in V}R_{G\cup F}(s,v)
        =
        \diam_{G\cup F}(s),
    \]
    which proves \eqref{eq:set_diam_opt}.

    For the converse, we start by comparing $R_{G\cup E_C}(s,v)$ with
    $R_G(\{s\}\cup C,v)$. Fix a vertex $v$, and let $f^{*}$ be a
    minimum-energy unit flow from $v$ to the set $\{s\}\cup C$ in $G$. Then by
    equation \ref{eq:set-resistance-flow},
    \[
        \mathcal{E}(f^{*})
        =
        R_G(\{s\}\cup C,v).
    \]
    We extend $f^{*}$ to create a new unit flow $f$ from $v$ to $s$ in $G\cup E_C$ by
    routing the flow that reaches each vertex $c_i\in C$ through the added
    edge $(s,c_i)$, as illustrated in Figure~\ref{fig:flow-energy}. If $f_i$
    is the amount of flow routed through $(s,c_i)$, then
    \[
        \mathcal{E}(f)
        =
        \sum_{c_i\in C}f_i^2+R_G(\{s\}\cup C,v).
    \]
    Since $f_i\ge0$ for all $i$ and $\sum_i f_i=1$, we have
    \[
        \mathcal{E}(f)
        =
        \sum_{c_i\in C}f_i^2+R_G(\{s\}\cup C,v)
        \le
        \bigl(\sum_{c_i\in C}f_i\bigr)^2
        +R_G(\{s\}\cup C,v)
        \le
        1+R_G(\{s\}\cup C,v).
    \]
    By Thomson's principle in equation \ref{eq:thomson's},
    \[
        R_{G\cup E_C}(s,v)
        \le
        \mathcal{E}(f)
        \le
        1+R_G(\{s\}\cup C,v).
    \]
    Taking the maximum over all $v\in V$ gives
    \[
        \diam_{G\cup E_C}(s)
        \le
        1+\max_{v\in V}R_G(\{s\}\cup C,v),
    \]
    proving \eqref{eq:rev_diam_opt} and completing the proof.
\end{proof}

\section{Proofs from Section~\ref{sec:css}}\label{app:css}

\subsection{Proof of Proposition~\ref{prop:leverage-score-residual}}\label{app:prop44}

\begin{proof}
Let $\sum_{j\in J}x_jx_j^\top = \sum_{a=1}^{s}\sigma_a u_au_a^\top$ be an eigendecomposition on its nonzero eigenspace, where $s\le d$, $\sigma_a>0$, and $\{u_1,\ldots,u_s\}$ spans $S$. Extend these vectors to an orthonormal basis $\{u_1,
\ldots,u_d\}$ of $\mathbb{R}^d$. Then
\[
    \left(\Delta I_d+\sum_{j\in J}x_jx_j^\top\right)^{-1}
    =
    \sum_{a=1}^{s}\frac{1}{\Delta+\sigma_a}u_au_a^\top
    +
    \sum_{a=s+1}^{d}\frac{1}{\Delta}u_au_a^\top.
\]
Therefore,
\[
    x_i^\top\left(\Delta I_d+\sum_{j\in J}x_jx_j^\top\right)^{-1}x_i
    =
    \sum_{a=1}^{s}\frac{(x_i^\top u_a)^2}{\Delta+\sigma_a}
    +
    \sum_{a=s+1}^{d}\frac{(x_i^\top u_a)^2}{\Delta}.
\]
If the left-hand side is at most $\tau$, then, since all terms are nonnegative,
\[
    \sum_{a=s+1}^{d}\frac{(x_i^\top u_a)^2}{\Delta}
    \le \tau \implies 
    \sum_{a=s+1}^{d}(x_i^\top u_a)^2\le \tau\Delta.
\]
Because $S=\spanop\{u_1,\ldots,u_s\}$ and $S^\perp=\spanop\{u_{s+1},\ldots,u_d\}$, we have
\[
    \|(I_d-\Pi_S)x_i\|_2^2
    =\|\Pi_{S^\perp}x_i\|_2^2
    =\sum_{a=s+1}^{d}(x_i^\top u_a)^2
    \le \tau\Delta.
\]
This proves the proposition.
\end{proof}

\subsection{Proof of Theorem~\ref{thrm:final_thrm_linf_continuous}}\label{app:thrm:final_thrm_linf}
\begin{proof}
In Steps 2 and 3, Algorithm \ref{alg:linf-css} initializes the binary-search interval
$[\Delta_{min},\Delta_{max}]$ and sets the current candidate solution to be empty.
The while loop in Step 4 then performs a binary search over the value of the optimal
objective. In particular, it also considers a value $\Delta$ satisfying
\[
    \Delta^*\le \Delta \le (1+\delta)\Delta^* .
\]
For this value of $\Delta$, Step 6 runs the one-swap local search procedure and
computes a set $J_\Delta$ of columns by maximizing the regularized determinant objective
\[
    J_\Delta
    =
    \argmax_{J\subseteq[n],\, |J|\le (1+\epsilon)r}
    \det\!\left(
        \Delta I_d+\sum_{j\in J}x_jx_j^\top
    \right).
\]
Step 7 then forms the corresponding selected column set
\[
    C_\Delta=\{x_j:j\in J_\Delta\}.
\]

Let $B^*$ be an optimal subspace of dimension at most $r$ attaining $\Delta^*$. By the definition of $\Delta^*$ and the fact that $\Delta\ge \Delta^*$, the subspace $B^*$
satisfies the hypothesis of Lemma \ref{lem:det-rounding} for the value $\Delta$.
Applying Lemma \ref{lem:det-rounding} with budget $r$ to the set $J_\Delta$, and
writing
\[
    \spanop(C_\Delta)=\spanop\{x_j:j\in J_\Delta\},
\]
we obtain, for every $i\in[n]$,
\[
    \|(I_d-\Pi_{\spanop(C_\Delta)})x_i\|_2^2
    \le
    \left(\frac{1+3\epsilon+\epsilon^2}{\epsilon^2}\right)\Delta
    \le
    \left(\frac{1+3\epsilon+\epsilon^2}{\epsilon^2}\right)(1+\delta)\Delta^* .
\]
Equivalently, the value computed in Step 8 satisfies
\[
    R_\Delta=
    \bigl\|X-\Pi_{\spanop(C_\Delta)}X\bigr\|_{(2,\infty)}^2
    \le
    \left(\frac{1+3\epsilon+\epsilon^2}{\epsilon^2}\right)\Delta.
\]
Thus $J_\Delta$ satisfies the acceptance condition in Step 9 of Algorithm
\ref{alg:linf-css}. Consequently, Steps 10 and 11 update the current best value and
store $J_\Delta$ as the current candidate solution, and Step 12 shrinks the upper end
of the binary-search interval. If the condition in Step 9 fails in any other iteration,
Step 14 raises the lower end of the interval. Therefore, when the loop terminates, the
return step outputs the best accepted candidate found during the binary search. If
$C^*$ denotes the span of the final returned columns, then its objective value is no
larger than the value achieved by $C_\Delta$. Therefore,
\[
    \|(I_d-\Pi_{C^*})X\|_{(2,\infty)}^2
    \le
    \|(I_d-\Pi_{\spanop(C_\Delta)})X\|_{(2,\infty)}^2
    \le
    \left(\frac{1+3\epsilon+\epsilon^2}{\epsilon^2}\right)(1+\delta)\Delta^* .
\]
Also, by Step 6, the returned set has size at most $(1+\epsilon)r$. This proves the theorem.
\end{proof}

\subsection{Proof of Theorem~\ref{thm:linf-css-tightness}}\label{app:linf-css-tightness}

\begin{proof}
Write $\ell=r/m$, which is an integer because $m$ divides $r$. Let
$n=m(\ell+1)$, and partition the columns of $X$ into $m$ groups
$g_1,\ldots,g_m$, each containing $\ell+1$ vectors. Let $U_i$ denote the
subspace spanned by the vectors in $g_i$, where $\dim(U_i)=\ell+1$. Choose
the subspaces $U_1,\ldots,U_m$ to be mutually orthogonal, so that the full
column space $H$ can be written as
\[
H = \bigoplus_{b=1}^m U_b, \qquad \dim(U_b) = \ell+1.
\]
Decompose each space $U_i$ into orthogonal subspaces $V_i$ and $Z_i$:
\[
U_i = V_i \bigoplus Z_i, \qquad \dim(V_i)=\ell \text{ and } \dim(Z_i)=1.
\]
For each group $g_b$, choose its $\ell+1$ vectors
$\{x_{b,i}\}_{i\in[0,\ell]}$ as
\[
x_{b,i} = v_{b,i} + \alpha z_b.
\]
Here, $\alpha>0$ is a constant, $z_b\in Z_b$ is a unit vector, and
$\{v_{b,i}\}_{i\in[0,\ell]}\subseteq V_b$ forms a unit regular simplex
centered at the origin. Thus,
\[
\sum_{i=0}^{\ell} v_{b,i}=0,
\qquad
v_{b,i}\cdot v_{b,j}= -\frac{1}{\ell}
\quad\text{for }i\neq j.
\]
For the constructed matrix $X$, we begin the proof by upper-bounding the
denominator, namely the optimal squared $\ell_{(2,\infty)}$ error over all
$r$-dimensional subspaces. To do so, we exhibit a particular
$r$-dimensional subspace. Let
$B=\bigoplus_{b=1}^m V_b$. Since $\dim(B)=\ell m=r$, for every $b$ and
$i$ we have
\[
\left(I_d-\Pi_B\right)x_{b,i} = \alpha z_b,
\]
and hence
\[
\left\|(I_d-\Pi_B)X\right\|_{(2,\infty)}^2 = \alpha^2
\]
This implies
\begin{equation} \label{eq:k_dim_subspace_bound}
\min_{\substack{B\subseteq\mathbb{R}^d\\ \dim(B)\le r}}
\left\|(I_d-\Pi_B)X\right\|_{(2,\infty)}^2
\le \alpha^2 .
\end{equation}
We now turn to the numerator and establish the required lower bound for the
constructed matrix $X$. The column space $H$ has dimension
$m(\ell+1)=r+m$. Therefore, selecting a set $C$ of
$|C|=r+t=r+m-1$ columns leaves exactly one column unselected. Without loss
of generality, let the unselected column be $x_{b,0}$. Since every other
column is selected, the maximum projection residual is attained by
$x_{b,0}$, and hence
\[
    \left\|
        \left(I_d-\Pi_{\spanop\{x_j:j\in C\}}\right)X
    \right\|_{(2,\infty)}^2
    =
    \left\|
        \left(I_d-\Pi_{\spanop\{x_j:j\in C\}}\right)x_{b,0}
    \right\|_2^2.
\]
By the orthogonality of the subspaces corresponding to distinct groups, the
columns selected from groups other than $g_b$ do not affect the projection
of $x_{b,0}$. Consequently,
\[
    \left\|
        \left(I_d-\Pi_{\spanop\{x_j:j\in C\}}\right)x_{b,0}
    \right\|_2^2
    =
    \left\|
        \left(I_d-\Pi_{\spanop\{x_{b,j}:j\in[1,\ell]\}}\right)x_{b,0}
    \right\|_2^2.
\]
The following lemma evaluates the latter quantity.
\begin{lemma}\label{lem:single-block-residual}
\[
    \left\|
        \left(I_d-\Pi_{\spanop\{x_{b,j}:j\in[1,\ell]\}}\right)x_{b,0}
    \right\|_2^2
    =
    \frac{\alpha^2(\ell+1)^2}{1+\alpha^2\ell^2}.
\]
\end{lemma}
\begin{proof}
The proof is differed to Appendix~\ref{app:single-block-residual}.
\end{proof}

\noindent With Lemma~\ref{lem:single-block-residual} established, we now observe that  


\[
\begin{aligned}
    \left\|
        \left(I_d-\Pi_{\spanop\{x_j:j\in C\}}\right)X
    \right\|_{(2,\infty)}^2 = \frac{\alpha^2(\ell+1)^2}{1+\alpha^2\ell^2}.
\end{aligned}
\]
Since this holds for every such set $C$,
\[
    \min_{\substack{C\subseteq[n]\\ |C|\le r+t}}
    \left\|
        \left(I_d-\Pi_{\spanop\{x_j:j\in C\}}\right)X
    \right\|_{(2,\infty)}^2
    =
    \frac{\alpha^2(\ell+1)^2}{1+\alpha^2\ell^2}.
\]
Combining this with the $r$-dimensional subspace lower bound in equation \ref{eq:k_dim_subspace_bound} gives
\[
\frac{
    \displaystyle
    \min_{\substack{C\subseteq[n]\\ |C|\le r+t}}
    \left\|
        \left(I_d-\Pi_{\spanop\{x_j:j\in C\}}\right)X
    \right\|_{(2,\infty)}^2
}{
    \displaystyle
    \min_{\substack{B\subseteq\mathbb{R}^d\\ \dim(B)\le r}}
    \left\|
        \left(I_d-\Pi_B\right)X
    \right\|_{(2,\infty)}^2
}
\ge
\frac{(\ell+1)^2}{1+\alpha^2\ell^2}.
\]
Using $\ell=r/m=r/(t+1)$, we obtain
\[
\frac{
    \displaystyle
    \min_{\substack{C\subseteq[n]\\ |C|\le r+t}}
    \left\|
        \left(I_d-\Pi_{\spanop\{x_j:j\in C\}}\right)X
    \right\|_{(2,\infty)}^2
}{
    \displaystyle
    \min_{\substack{B\subseteq\mathbb{R}^d\\ \dim(B)\le r}}
    \left\|
        \left(I_d-\Pi_B\right)X
    \right\|_{(2,\infty)}^2
}
\ge
\left(1+\frac{r}{t+1}\right)^2.
\]
This completes the proof of Theorem~\ref{thm:linf-css-tightness}.
\end{proof}